\documentclass{SciPost}

\hypersetup{
    colorlinks,
    linkcolor={red!50!black},
    citecolor={blue!50!black},
    urlcolor={blue!80!black}
}
\usepackage{tikz}
\usetikzlibrary{arrows.meta,positioning,backgrounds,decorations.pathmorphing}

\usepackage[bitstream-charter]{mathdesign}
\usepackage{listings}
\usepackage{xcolor}
\usepackage{tabularx}
\usepackage[section]{placeins}
\usepackage{lineno}
\usepackage{caption}
\usepackage{xurl}
\usepackage{orcidlink}

\definecolor{codebackground}{RGB}{245,245,245}
\definecolor{codeborder}{RGB}{220,220,220}

\lstdefinestyle{shellcommands}{
    language=bash,
    basicstyle=\ttfamily\small,
    numbers=left,
    numberstyle=\tiny\color{gray},
    numbersep=8pt,
    backgroundcolor=\color{codebackground},
    frame=single,
    rulecolor=\color{codeborder},
    framerule=0.3pt,
    framesep=6pt,
    xleftmargin=2em,
    breaklines=true,
    breakatwhitespace=true,
    showstringspaces=false,
    keepspaces=true,
    columns=fullflexible
}

\DeclareSymbolFont{usualmathcal}{OMS}{cmsy}{m}{n}
\DeclareSymbolFontAlphabet{\mathcal}{usualmathcal}

\fancypagestyle{SPstyle}{
\fancyhf{}
\lhead{\colorbox{scipostblue}{\bf \color{white} ~SciPost Physics Codebases }}
\rhead{{\bf \color{scipostdeepblue} ~Submission }}

\fancyfoot[C]{\textbf{\thepage}}
}

\AtBeginDocument{\nolinenumbers}

\begin{document}
\begin{flushright}
    \small KA-TP-50-2026, P3H-26-114
\end{flushright}

\pagestyle{SPstyle}

\begin{center}{\Large \textbf{\color{scipostdeepblue}{
Machine-learning-guided simplification of spinor-helicity expressions\\
}}}\end{center}

\begin{center}{\textbf{
Gudrun Heinrich\textsuperscript{1$\star$}\,\orcidlink{0000-0002-0834-3011},
Yingxuan Xu\textsuperscript{1}\,\orcidlink{0000-0001-6135-8864}
and Chenyang Zhang\textsuperscript{1}\,\orcidlink{0009-0002-6087-1679}
}}\end{center}

\begin{center}
{\bf 1} Institute for Theoretical Physics, KIT,
Wolfgang-Gaede-Straße 1, 76131 Karlsruhe, Germany
\\[\baselineskip]

$\star$ \href{mailto:gudrun.heinrich@kit.edu}{\small gudrun.heinrich@kit.edu}
\end{center}

\section*{\color{scipostdeepblue}{Abstract}}
\textbf{\boldmath{
The spinor-helicity formalism often provides remarkably compact representations of scattering amplitudes, but finding these forms can be challenging. We present a codebase combining exact symbolic simplification with graph-neural-network-guided Monte Carlo tree search (GNN-MCTS), which explores transformation sequences beyond the reach of greedy simplification. A curriculum-based training strategy allows the model to learn from successful searches and progressively tackle more difficult problems. We demonstrate the capabilities of the codebase on five- and six-gluon tree amplitudes and generalized unitarity cuts arising in multi-loop calculations. In particular, an expression from a three-loop five-point calculation is simplified from 134,577 to 12 terms, illustrating the potential of the method for challenging amplitude calculations.
}}

\vspace{\baselineskip}

\noindent\textcolor{white!90!black}{%
\fbox{\parbox{0.975\linewidth}{%
\textcolor{white!40!black}{\begin{tabular}{lr}%
  \begin{minipage}{0.57\linewidth}%
    {\small Copyright attribution to authors. \newline
    This work is a submission to SciPost Physics Codebases. \newline
    License information to appear upon publication. \newline
    Publication information to appear upon publication.}
  \end{minipage} & \begin{minipage}{0.37\linewidth}
    {\small Received Date \newline Accepted Date \newline Published Date}%
  \end{minipage}
\end{tabular}}
}}
}

\nolinenumbers

\vspace{10pt}
\noindent\rule{\textwidth}{1pt}
\tableofcontents
\noindent\rule{\textwidth}{1pt}
\vspace{10pt}

\section{Introduction}
\label{sec:intro}

The spinor-helicity formalism~\cite{Berends:1981rb,Kleiss:1985yh,Gunion:1985vca,Xu:1986xb,Mangano:1987xk,Gastmans:1990xh} provides a way to express scattering amplitudes in a compact form. 
Expressions that are cumbersome in terms of spinors and polarization vectors can often be reduced to a remarkably simple form in a helicity basis, as it makes underlying symmetries and gauge cancellations manifest, in particular for massless particles.
For example, tree amplitudes for the scattering of $n$ gluons where $n-2$ gluons have a particular helicity and the other two have the opposite helicity (called MHV amplitudes) can be reduced to an expression consisting of only one term, the Parke--Taylor formula ~\cite{Parke:1986gb,Berends:1987me}.

Since the first application of this method to loop amplitudes~\cite{Bern:1991aq,Kunszt:1993sd,Bern:1994zx}, it has played an important role in analytic calculations and the development of modern amplitude methods. Computational packages for symbolic manipulations in the spinor-helicity formalism include \texttt{S@M}~\cite{Maitre:2007jq} for \texttt{Mathematica} and \texttt{Spinney}~\cite{Cullen:2010jv} for \texttt{FORM}~\cite{Kuipers:2012rf,Davies:2026cci}.

Spinor-helicity expressions can take many algebraically equivalent forms, but their complexity can differ substantially. Although individual transformations can be performed efficiently using computer algebra systems, finding a sequence of transformations that leads to a compact expression remains challenging.

Machine learning provides a way to guide the search for effective sequences of transformations. Recent work has shown that neural networks~\cite{Cheung:2024svk,Shih:2026lmy} and training-free search~\cite{Fei:2026gwf} can help identify simpler representations of scattering amplitudes, while AI-guided search has also been used to improve amplitude calculations~\cite{Gu:2026zbf}. Rather than directly predicting simplified expressions, we use graph-neural-network-guided Monte Carlo tree search (GNN-MCTS) to explore sequences of exact algebraic transformations; for stronger performance on large expressions, our default GNN includes self-attention layers on top of graph message passing, as introduced in Sec.~\ref{sec:representation}. 

Our approach combines direct simplification with Monte Carlo tree search (MCTS). Direct simplification applies algebraic identities and spinor-basis reduction to simplify the expression. When this procedure reaches a point where no further reduction is found, which we call a \emph{plateau}, MCTS explores sequences of transformations that may enable further simplification. At each step, the neural network ranks the available transformations, and MCTS uses these scores to decide which branches of the search tree should be explored.

Training the neural network requires successful simplification paths, which become increasingly difficult to obtain for more complex expressions. We therefore developed a curriculum-based training strategy in which the model first learns from simpler problems and gradually progresses to more challenging ones. Successful model-guided searches are then used to generate additional training examples, progressively reducing the reliance on expert-generated solutions.

The method is implemented in a codebase that separates exact symbolic transformations from machine-learning guidance. The symbolic component generates and applies algebraic transformations and records the resulting simplification paths, while the neural network guides the search. This separation ensures that the algebraic validity of the results does not depend on the network's predictions.

We first test our method on 2000 spinor-helicity expressions generated by applying algebraic identities to simpler expressions. GNN-MCTS performs better than greedy simplification and unguided search. We then apply the method to five- and six-gluon tree amplitudes and to unitarity cuts at one, two, and three loops. As the same algebraic identities apply to each on-shell tree amplitude in the cut, the neural network trained on tree level dataset can also simplify unitarity cuts without retraining. In particular, we simplify an expression from a three-loop five-point calculation from 134,577 terms to just 12.

The paper is organised as follows. Section~\ref{sec:problem-method} introduces the simplification problem and our approach, followed by the codebase implementation in Section~\ref{sec:codebase}. Applications and representative examples are presented in Section~\ref{sec:applications}, while installation and usage instructions are provided in Section~\ref{sec:installation-usage}. Validation procedures and independent checks are described in Section~\ref{sec:output}, followed by benchmark comparisons, search performance, and computational cost in Section~\ref{sec:performance}. Conclusions are presented in Section~\ref{sec:conclusion}.

\section{Problem and method}
\label{sec:problem-method}

\subsection{Spinor-helicity simplification}
\label{sec:problem}

In four dimensions, the spinor-helicity formalism provides a convenient way to describe massless particles. For each massless momentum $p_i^\mu$, we introduce a left-handed (holomorphic) two-component Weyl spinor $\lambda_{i,\alpha}$ and a right-handed (anti-holomorphic) two-component Weyl spinor $\tilde{\lambda}_{i,\dot{\alpha}}$, which satisfy
\begin{equation}
p_i^\mu(\sigma_\mu)_{\alpha\dot{\alpha}}
= \lambda_{i,\alpha}\tilde{\lambda}_{i,\dot{\alpha}},
\end{equation}
where $\sigma_\mu=(1,\vec{\sigma})$ contains the identity and Pauli matrices. We denote $\lambda_i$ and $\tilde{\lambda}_i$ by $|i\rangle$ and $|i]$ (referred to below as \emph{angle} and \emph{square spinors}), respectively. Their Lorentz-invariant holomorphic and anti-holomorphic contractions are defined as
\begin{equation}
\langle ij\rangle
\equiv
\epsilon^{\alpha\beta}
\lambda_{i,\alpha}\lambda_{j,\beta},
\qquad
[ij]\equiv
\epsilon^{\dot{\alpha}\dot{\beta}}
\tilde{\lambda}_{i,\dot{\alpha}}
\tilde{\lambda}_{j,\dot{\beta}},
\end{equation}
which we refer to as \emph{angle brackets} and \emph{square brackets}, respectively, throughout the remainder of the paper.

The spinor products are not independent. For example, they satisfy the Schouten identity
\begin{equation}
\langle ij\rangle\langle kl\rangle
+
\langle jk\rangle\langle il\rangle
+
\langle ki\rangle\langle jl\rangle
=0,
\label{eq:schouten}
\end{equation}
with an analogous identity for square brackets. Momentum conservation, $\sum_{r=1}^n p_r=0$, also implies
\begin{equation}
\sum_{r=1}^n \langle ir\rangle[rj]=0.
\label{eq:momcons}
\end{equation}

These identities are commonly used to simplify spinor-helicity expressions. However, they are reversible, and the same expression can often be transformed in many different ways. The most useful sequence of transformations is therefore not always obvious. A transformation that temporarily increases the complexity of an expression may expose cancellations at a later stage. Standard rule-based simplification, when restricted to locally improving transformations, can therefore become trapped in a local minimum. Finding a compact expression therefore becomes a search problem over sequences of algebraic transformations.

\subsection{Exact symbolic representation and transformations}
\label{sec:representation}

Before applying the simplification rules, each expression is converted to a standard representation. Otherwise, the same expression may appear in different forms due to bracket orientation, factor ordering, or uncollected terms, making intermediate expressions difficult to compare.

\textbf{Canonical form.} For the four- and five-point scattering configurations considered here, spinor-helicity expressions can be represented as sparse Laurent polynomials. An expression \(E\) can be written as
\begin{equation}
E=
\sum_{t=1}^{T}
c_t
\prod_{i<j}
\langle ij\rangle^{\alpha_{t,ij}}
\prod_{i<j}
[ij]^{\beta_{t,ij}},
\qquad
c_t\in\mathbb{Q}(i),
\qquad
\alpha_{t,ij},\beta_{t,ij}\in\mathbb{Z}.
\label{eq:laurent}
\end{equation}
Negative exponents encode denominator factors. We fix the orientation of each spinor bracket by requiring \(i<j\) in \(\langle ij\rangle\) and \([ij]\), with the corresponding antisymmetry signs absorbed into the coefficients. Within each monomial, bracket factors are ordered lexicographically by bracket type and particle labels. Identical monomials are then collected, vanishing terms are removed, and the remaining terms are sorted lexicographically by their ordered lists of bracket--exponent pairs (omitting zero exponents and excluding coefficients). Once an expression reached this form, we can call it canonical form in the following statement. 

Thus differences in notation and ordering has been removed, allowing intermediate expressions to be compared consistently. Further simplification requires algebraic identities that relate different canonical forms.

At higher multiplicity, however, more general denominators arise that cannot be represented by negative powers of individual spinor brackets. For example, at five points, momentum conservation gives
\begin{equation}
P_{123}^2\equiv(p_1+p_2+p_3)^2=(p_4+p_5)^2
=\langle45\rangle[54].
\end{equation}
At six points, the same invariant takes the form
\begin{equation}
P_{123}^2
\equiv
\langle12\rangle[21]
+\langle13\rangle[31]
+\langle23\rangle[32].
\end{equation}
Thus, a denominator containing \(P_{123}^2\) cannot in general be represented as a Laurent monomial in individual spinor brackets.

To accommodate such denominators, polynomial factors are kept explicitly. Sums, products, and powers are stored without expanding every product, and repeated subexpressions can be shared. This extends the symbolic representation to factorised rational expressions.

The symbolic transformations are based on Schouten identities, momentum conservation, and relations obtained by squaring momentum sums and using the on-shell conditions \(p_i^2=0\). For factorised rational expressions, simplification also involves identity substitutions, factorisation, and, where applicable, rational cancellation after a change to independent spinor coordinates. Such operations require particular care, since cancelling denominator factors or changing coordinates may introduce restrictions on the domain where the expressions are equivalent. We therefore preserve the original nonzero conditions on denominators, track any additional coordinate restrictions, and verify that the resulting expressions are algebraically equivalent to the input on their common domain.

The same simplification methods can also be applied to loop-level calculations through generalized unitarity cuts, which express contributions to loop amplitudes as products of on-shell tree amplitudes and are widely used to construct loop integrands. Each tree amplitude satisfies its own momentum-conservation condition, which must be imposed separately:
\begin{equation}
\sum_r c_{vr}p_r=0,
\qquad
\sum_r c_{vr}\langle ir\rangle[rj]=0.
\label{eq:vertex-momentum}
\end{equation}
The coefficients $c_{vr}$ specify the momentum flow into vertex $v$, with a shared cut momentum entering its two vertices with opposite signs. Keeping these constraints separate ensures that the algebraic transformations respect momentum conservation at each vertex.

Since the same algebraic identities apply to each on-shell tree amplitude, the neural network trained on tree-level expressions can also be used to simplify unitarity cuts without retraining on loop-level data, while constructed multi-vertex cut examples can also be included in the same training procedure for harder loop plateaus.

\textbf{Complexity definition.} We define $n_{\rm term}$ as the number of terms left after expanding products in the numerator and collecting identical terms, while keeping multi-term denominator factors intact. To distinguish factorised expressions that share the same term count, we define the structural complexity $C$: each occurrence of an atomic symbol (such as a spinor bracket or rational coefficient) contributes $1$, each sum or product contributes $1$ regardless of the number of operands, and each power contributes $2$ (for the power operation and exponent) in addition to the cost of its base. For example, $ab+ac$ has $C=7$ (four symbols, two products, and one sum), whereas $a(b+c)$ has $C=5$ (three symbols, one product, and one sum), while both have $n_{\rm term}=2$ after expansion. In both direct simplification and GNN-MCTS, candidate expressions are ranked first by fewer terms $n_{\rm term}$ and then by smaller $C$, which breaks ties when $n_{\rm term}$ is unchanged and decides whether factorisation or search steps are accepted.

\textbf{Self-attention across distant terms.}
Canonical ordering can place two terms that combine under a single algebraic identity far apart in a long sum. Consider, for example, the colour-ordered five-gluon tree amplitude $A_5^{\mathrm{MHV}}(1^-,2^-,3^+,4^+,5^+)$ computed with FeynArts and FeynCalc~\cite{Hahn:2000kx,Shtabovenko:2023idz} using cyclic polarization references $(p_2,p_3,p_4,p_5,p_1)$, which expands to 156 Laurent terms (up to an overall prefactor). In canonical order, 137 intervening terms separate the 14th and 152nd terms,
\begin{equation}
T_{14}=-\frac{2\langle14\rangle\langle24\rangle[34]^2}
             {\langle12\rangle\langle45\rangle^2[12]^2},
\qquad
T_{152}=\frac{2\langle24\rangle[23][34]}
             {\langle45\rangle^2[12]^2}.
\label{eq:distant-pair}
\end{equation}
Yet momentum conservation in Eq.~(\ref{eq:momcons}) for $(i,j)=(1,3)$ gives $\langle12\rangle[23]-\langle14\rangle[34]=\langle15\rangle[35]$, so factoring out their common Laurent monomial merges them directly into a single term:
\begin{equation}
T_{14}+T_{152}
=\frac{2\langle24\rangle[34]}{\langle12\rangle\langle45\rangle^2[12]^2}
 \big(\langle12\rangle[23]-\langle14\rangle[34]\big)
=\frac{2\langle15\rangle\langle24\rangle[34][35]}
      {\langle12\rangle\langle45\rangle^2[12]^2}.
\label{eq:distant-merge}
\end{equation}
A scan restricted to nearby terms in canonical order misses such non-adjacent pairs, while a standard message-passing graph neural network(GNN) propagates information only along graph edges, so distant summands interact only indirectly through the shared sum node. To capture such long-range relations within the same GNN-MCTS search framework, Transformer self-attention layers~\cite{vaswani2017attention} can be added on top of graph message passing: each term's representation is updated as a relevance-weighted combination of all other terms in a single layer, allowing matching partners such as $T_{14}$ and $T_{152}$ to attend directly to each other regardless of how many terms separate them. Throughout this paper, we refer to this architecture uniformly as GNN-MCTS and include Transformer self-attention by default (Sec.~\ref{sec:codebase})

\subsection{Simplification algorithm}
\label{sec:closure}

Our simplification algorithm combines direct simplification with GNN-guided Monte Carlo tree search (GNN-MCTS). Direct simplification uses greedy algebraic transformations and spinor-basis reduction to reduce the complexity of an expression. When these methods cannot find further improvements, GNN-MCTS searches for sequences of transformations that may enable additional simplification. The two approaches are applied iteratively to obtain increasingly compact expressions.

\subsubsection{Direct simplification}

Direct simplification begins with a greedy procedure that applies algebraic identities to reduce the number of terms in an expression. For a given expression $E$, we identify all applicable transformations and evaluate the reduction in the number of terms produced by each candidate:
\begin{equation}
g(E,a)=m-n,
\label{eq:gain}
\end{equation}
where $m$ and $n$ are the numbers of terms before and after applying transformation $a$, respectively, with equal terms collected. We apply the transformation with the largest positive gain and repeat this procedure until no further reduction is found.

Greedy simplification can miss cancellations involving several terms, especially when combining them first requires a common denominator. To put a group of terms over a common denominator, we take the highest power of each distinct denominator factor present in the group, multiply each numerator by its missing factors, and sum the resulting numerators while keeping the common denominator factorised. 

When an expression contains multiple distinct multi-term polynomial denominators (such as different multi-particle propagator channels), direct simplification avoids blind global cross-multiplication: it first normalises each multi-term denominator factor to unit leading coefficient, partitions the sum into groups sharing the same multi-term denominator, and simplifies each group independently. Combining distinct denominator groups—either pairwise or globally via spinor-basis reduction—is attempted only if the resulting expression strictly improves the ranking in $(n_{\rm term}, C)$; otherwise the grouped representation is kept intact for subsequent GNN-MCTS search.

To expose cancellations involving many terms, we also use \emph{spinor-basis reduction}. Choosing two angle-spinor reference legs $(p,q)$ ($\langle pq\rangle\neq 0$) and two square-spinor reference legs $(r,s)$ ($[rs]\neq 0$), we expand the remaining spinors in these two-component bases,
\begin{equation}
|i\rangle = u_i|p\rangle + v_i|q\rangle,
\qquad
|i] = U_i|r] + V_i|s],
\label{eq:spinor-basis-expansion}
\end{equation}
with $u_i=\langle iq\rangle/\langle pq\rangle$, $v_i=\langle pi\rangle/\langle pq\rangle$, $U_i=[is]/[rs]$, and $V_i=[ri]/[rs]$. Momentum conservation $\sum_i w_i|i\rangle[i|=0$ is imposed by solving linearly for the two dependent square spinors $|p]$ and $|q]$ in terms of the remaining $4n-10$ free coordinates (or analogously across coupled vertex relations for multi-loop cuts). Every bracket becomes a polynomial in these coordinates, $\langle ij\rangle=\langle pq\rangle(u_i v_j - v_i u_j)$ and $[ij]=[rs](U_i V_j - V_i U_j)$, so Schouten and momentum-conservation identities hold automatically. Putting the expression over a factored common denominator, we cancel common factors by exact multivariate polynomial division and factorisation, translate surviving factors back into spinor brackets via the inverse map, and cross-multiply original and reduced forms to certify exact rational equivalence while retaining $\langle pq\rangle\neq 0$ and $[rs]\neq 0$ in the algebraic equivalence check.

When direct simplification finds no further reduction, we refer to this stopping point as a \emph{plateau}. In common simplifier direct simplification includes both greedy identities and spinor-basis reduction. When the direct simplification drop into a plateau, the method followed will take over the simplification process and attempt to find a path out of the plateau.

\subsubsection{Monte Carlo Tree Search}

Reaching a plateau does not necessarily mean that the expression is in its simplest form. Further simplification may require a sequence of algebraic transformations that temporarily increases the number of terms before enabling additional cancellations. We use Monte Carlo tree search (MCTS) to explore such sequences.

Starting from the plateau expression, each allowed transformation produces a new expression, to which further transformations can be applied. These possibilities form a search tree, with the plateau expression at the root, canonical spinor-helicity expressions at the nodes, and algebraic transformations along the edges.

The number of possible transformation sequences grows rapidly with search depth, making exhaustive enumeration impractical. MCTS therefore explores the tree selectively, using information from previous search iterations to identify promising transformations. In each search round, we cap the \emph{search depth}, the maximum number of consecutive transformations explored from the current state before committing an improving path and starting the next round.

The search is guided by a neural network trained on verified simplification paths, as described in Sec.~\ref{sec:training}. At each step, the network helps MCTS decide which algebraic transformations to explore. Given an expression $s$, it assigns a score $u(s,a)$ to each allowed transformation $a$, indicating how promising that transformation is for further simplification. These scores are converted into probabilities,
\begin{equation}
P(s,a)=\frac{\exp u(s,a)}
{\sum_{b\in\mathcal A(s)}\exp u(s,b)},
\label{eq:softmax}
\end{equation}
where $\mathcal A(s)$ is the set of allowed transformations for expression $s$. The resulting probabilities serve as prior estimates of which transformations are worth exploring.

The network also predicts a value $V(s)$ that estimates the potential for further simplification from the current expression.
At each node, MCTS selects transformations using the PUCT (Polynomial Upper Confidence Tree~\cite{2020arXiv201211045C}) score
\begin{equation}
S(s,a)
=
Q(s,a)
+
c_{\rm puct}
P(s,a)
\frac{
\sqrt{\sum_b N(s,b)}
}{
1+N(s,a)
}.
\label{eq:puct}
\end{equation}
Here $Q(s,a)$ represents the estimated value of choosing transformation $a$ from expression $s$, based on previous search results, while $N(s,a)$ counts how often that transformation has been explored. The first term favors transformations that have performed well in previous searches, while the second encourages exploration of promising but less frequently visited transformations. The parameter $c_{\rm puct}$ controls the balance between these two effects. 

After exploring a new expression, MCTS propagates its predicted value back through the search tree to update $Q(s,a)$ along the explored path. Thus a graph-neural-network can guide Monte Carlo tree search to search out of the plateau, then the method will be called as GNN-MCTS(graph-neural-network-guided Monte Carlo tree search) in the following, using the default self-attention GNN.

An expression may admit many possible transformations, making it expensive to explore all of them. We therefore use progressive widening, which initially considers only a small number of transformations favored by the neural network. As the search visits an expression more often, additional transformations are gradually included.

On the other hand, different sequences of transformations may lead to the same expression. We identify such repeated expressions to avoid exploring them multiple times. The progressive-widening rule and search limits are given in Appendix~\ref{app:search-settings}.

\subsubsection{Stopping criteria and definition of success}
\label{sec:stopping-success}

Because MCTS explores only a limited part of the search tree, the algorithm may stop without finding the simplest possible expression. We must therefore distinguish between the reason why the search stops and whether the desired simplification has been achieved.

The algorithm stops when a predefined simplification goal is reached: 
(i)~the expression is reduced to a single term or zero (or reaches a user-specified target term count); (ii)~no valid algebraic transformations remain available; (iii)~a preset computational budget is reached. Here, the computational budget denotes the fixed resource limits configured before a run: the time limit, the maximum number of search rounds or MCTS simulations (root visits), or the search-depth or candidate-action limits (Table~\ref{tab:simplify-options} and Appendix~\ref{app:search-settings}). Whenever the search stops before reaching a single term or zero, the solver returns the shortest verified expression found so far (ranked by fewer terms $n_{\rm term}$, with lower structural complexity $C$ breaking ties) without claiming that no simpler form exists.

To determine whether the returned expression constitutes a successful simplification, we must first establish its algebraic correctness. We verify the result by replaying the transformations from the original expression and checking their equivalence, including the conditions required for rational cancellations and spinor-basis changes. We consider the simplification successful if the result is algebraically correct and meets the chosen simplification goal.

For benchmarks with known reference expressions, we also check whether the solver reproduces the expected results. These references are used only for evaluation and are never provided to the solver during the search.

\subsection{Curriculum learning and search-generated supervision}
\label{sec:curriculum-foundations}

The GNN-MCTS algorithm described above relies on a neural network to guide the search for successful simplification paths. Training this network, however, requires examples of such paths, which become increasingly difficult to obtain for more complex expressions. We therefore adopt curriculum learning, starting with simpler problems and gradually introducing more challenging ones as the network improves, making better use of the limited training data~\cite{BengioEtAl2009,NarvekarEtAl2020CurriculumSurvey,PortelasEtAl2020}.

To organise the curriculum, we need a measure of how difficult a simplification problem is. We use the minimum number of transformations required to escape a plateau, which we call the bridge depth $d_\kappa(r)$:
\begin{equation}
d_{\kappa}(r)
=
\min\left\{
k:
\exists a_1,\ldots,a_k,\quad
n_{\rm term}\!\left(
T^{(k)}_\kappa(r;a_1,\ldots,a_k)
\right)
<
n_{\rm term}(r)
\right\}.
\label{eq:certified-bridge-depth}
\end{equation}
Here $r$ denotes the expression at the plateau. The bridge depth measures how many transformations are needed to obtain an expression with fewer terms than $r$. In the formula, $T^{(k)}_\kappa(r;a_1,\ldots,a_k)$ denotes the result of applying $k$ successive transformations $a_1,\ldots,a_k$, with $\kappa$ specifying the fixed search conditions.

As the network improves, GNN-MCTS can solve more challenging problems and generate new training examples. During each search, MCTS explores different transformations and gradually identifies the more promising ones. We use this information to further train the network, so that its predictions can benefit from the search results.

Specifically, we use how often each transformation is explored during MCTS to define a probability distribution:
\begin{equation}
\pi(a\mid s)
=
\frac{N(s,a)^{1/\tau}}
{\sum_{b\in\mathcal{A}(s)} N(s,b)^{1/\tau}},
\qquad \tau>0.
\label{eq:policy-target}
\end{equation}
Here $N(s,a)$ counts how often MCTS selects transformation $a$ from expression $s$, and $\mathcal{A}(s)$ denotes the available transformations. The parameter $\tau$ controls how strongly the distribution favors frequently selected transformations. The network is then trained to reproduce this distribution, allowing it to learn from the search.

This iterative process follows the principle of expert iteration, in which search results are used to improve the neural network that guides subsequent searches~\cite{AnthonyEtAl2017ExpertIteration}. By combining previously verified simplification paths with new training examples generated by GNN-MCTS, the method progressively reduces its reliance on existing training data. The detailed training procedure is described in Sec.~\ref{sec:curriculum-workflow}.

\section{Codebase}
\label{sec:codebase}

\subsection{Overview}

The codebase separates exact symbolic computation from neural-network-guided search. The symbolic layer represents spinor-helicity expressions, generates and applies algebraic transformations, performs direct simplification, and verifies the results of the search. The search layer uses a neural network to guide the choice of transformations.

The same symbolic layer is also used during training to generate verified simplification paths. This separation allows the neural network to learn which transformations are promising, while the algebraic correctness of the results remains independent of its predictions.

\subsection{Architecture and implementation}

The symbolic environment provides a common representation and set of algebraic transformations for direct simplification, GNN-MCTS, and verification. This ensures that all three procedures operate on the same mathematical expressions and rules.

An important feature of the search is that the available transformations depend on the expression being simplified. For example, a Schouten identity may be applied at several different locations in one expression but at only a few locations in another. Instead of choosing from a fixed list of actions, the GNN therefore evaluates the transformations available for the current expression.

To handle this varying set of transformations, GNN-MCTS uses separate encoders for the current expression and each candidate transformation. Each expression is represented as a directed graph whose nodes are numbers, spinor brackets, parameters, and arithmetic operations, with edges linking each operation to its inputs; each candidate transformation is linked to the node where it acts and encodes the rule type and affected subexpressions. The message-passing GNN propagates information over this graph to capture local and global structure, then combines the expression and candidate representations to score each transformation and estimate $V(s)$.

To capture long-range cancellations in larger expressions, the model augments graph message passing with Transformer self-attention at two stages: term-level self-attention exchanges information directly across summands (as motivated in Sec.~\ref{sec:representation}), and candidate-level self-attention compares competing transformations before outputting a policy score and expected simplification gain for each candidate.

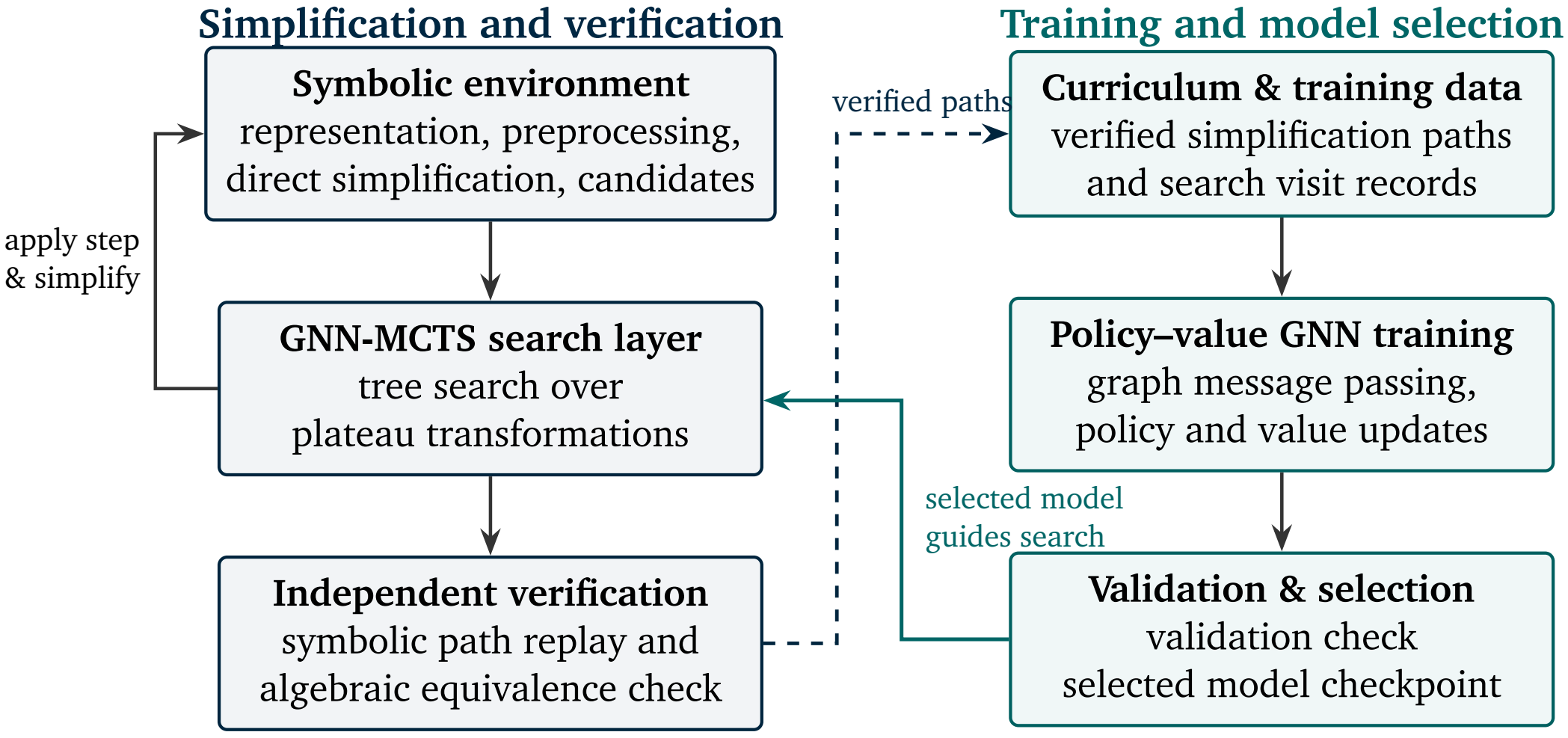
\begin{figure}[t]
\centering
\begin{tikzpicture}[
  font=\small,
  node distance=7mm and 11mm,
  box/.style={
    rectangle, rounded corners=2pt, draw=scipostdeepblue!85!black,
    fill=scipostdeepblue!5, line width=0.8pt, align=center,
    minimum width=4.8cm, inner sep=5pt
  },
  tbox/.style={
    rectangle, rounded corners=2pt, draw=teal!75!black,
    fill=teal!6, line width=0.8pt, align=center,
    minimum width=4.8cm, inner sep=5pt
  },
  arr/.style={-{Stealth[length=2.4mm]}, line width=0.85pt, draw=black!80},
  fb/.style={-{Stealth[length=2.4mm]}, line width=0.9pt, draw=scipostdeepblue!85!black, dashed}
]
\node[font=\bfseries, text=scipostdeepblue!90!black] (h1) at (0, 0.95) {Simplification and verification};
  \node[box] (sym) at (0, 0) {\textbf{Symbolic environment}\\representation, preprocessing,\\direct simplification, candidates};
  \node[box, below=of sym] (mcts) {\textbf{GNN-MCTS search layer}\\tree search over\\plateau transformations};
  \node[box, below=of mcts] (rep) {\textbf{Independent verification}\\symbolic path replay and\\algebraic equivalence check};
 \node[font=\bfseries, text=teal!80!black] (h2) at (7.0, 0.95) {Training and model selection};
  \node[tbox] (cur) at (7.0, 0) {\textbf{Curriculum \& training data}\\verified simplification paths\\and search visit records};
  \node[tbox, below=of cur] (trn) {\textbf{Policy--value GNN training}\\graph message passing,\\policy and value updates};
  \node[tbox, below=of trn] (val) {\textbf{Validation \& selection}\\validation check\\selected model checkpoint};
 \draw[arr] (sym) -- (mcts);
  \draw[arr] (mcts) -- (rep);
  \draw[arr] (cur) -- (trn);
  \draw[arr] (trn) -- (val);
 \draw[arr] (mcts.west) -- ++(-0.55,0) |- node[pos=0.25, left, font=\scriptsize, align=right] {apply step\\\& simplify} (sym.west);
  \draw[fb] (rep.east) -- ++(0.65,0) |- node[pos=0.75, above, font=\scriptsize, text=scipostdeepblue!90!black] {verified paths} (cur.west);
  \draw[arr, draw=teal!80!black, line width=0.95pt] (val.west) -- ++(-0.95,0) |- node[pos=0.25, right=2pt, font=\scriptsize, text=teal!80!black, align=left] {selected model\\guides search} ([yshift=-3pt]mcts.east);
\end{tikzpicture}
\caption{High-level architecture of the codebase, showing how exact symbolic operations, GNN-MCTS search, independent replay, and curriculum training interact in a closed improvement loop.}
\label{fig:code-architecture}
\end{figure}

Figure~\ref{fig:code-architecture} illustrates the organisation of the symbolic, search, and training components.
Here, the \emph{algebraic equivalence check} verifies that the simplified expression stays algebraically equivalent to the input without dividing by zero or introducing inconsistent kinematic assumptions. The \emph{validation check} tests each trained model on validation examples to decide whether to adopt the new checkpoint.

In our default workflow, the closed loop of
Fig.~\ref{fig:code-architecture} trains the main GNN used by
GNN-MCTS to handle large multi-pole and multi-loop
expressions. Within the same loop, reducing the network size
and adjusting the training reward also produces two
lightweight GNN models: a smaller, faster version for search
with direct simplification after each step, and a compact
fewer-term model trained to reduce the term count directly
through search steps alone (\emph{fewer-term search}). All
models share the same exact symbolic rules and independent
verifier, differing only in a capacity--speed trade-off: the
two lightweight models could be limited in complicated expressions, however running much faster and can be
invoked automatically on simpler expressions or reduce the term count further within
the same search budget (see
Appendix~\ref{app:network-variants}).

\subsection{Training objectives}
\label{sec:training}

The GNN is trained using two sources of data: previously verified simplification paths and successful MCTS searches. The former provide examples of transformations that lead to successful simplification, while the latter also provide information about which transformations are favored by the search. A verified path starts from a plateau and records a sequence of algebraic transformations leading to an expression with fewer terms or lower structural complexity $C$, from which direct simplification can continue.

The network learns two quantities: a policy $p_\theta(a|s)$ that assigns probabilities to the transformations available from an expression $s$, and a value $V(s)$ that estimates the outcome of searching for further simplification from $s$.

For previously verified simplification paths, several transformations from the same expression may lead to successful simplification. Rather than selecting a single correct transformation, we train the network to assign a high total probability to the verified successful choices. Denoting this set of transformations by $\mathcal{P}(s)$, the corresponding loss is
\begin{equation}
\mathcal{L}_{\rm mass}(s)
=
-\log
\left[
\sum_{a\in\mathcal{P}(s)}
p_\theta(a|s)
\right].
\label{eq:loss}
\end{equation}
The loss decreases as the total probability assigned to these transformations increases, without requiring the network to prefer one successful transformation over another.

Successful MCTS searches provide a second source of policy supervision. In this case, the network learns from the visit distribution $\pi(a|s)$ defined in Eq.~(\ref{eq:policy-target}), using
\begin{equation}
\mathcal{L}_{\rm visit}(s)
=
-\sum_{a\in\mathcal{A}(s)}
\pi(a|s)\log p_\theta(a|s).
\label{eq:visit-loss}
\end{equation}
Unlike supervision from verified paths, which identifies transformations known to succeed, this loss also captures the relative preferences developed during MCTS. Equivalent actions sharing search statistics are grouped when evaluating the loss. Unsuccessful searches do not contribute to this policy loss.

In addition to predicting which transformations to explore, the network estimates the outcome of a search through its value prediction $V(s)$. The value is trained at the root of each eligible search, using the target
\begin{equation}
z=
\begin{cases}
+1, & \text{if a successful escape is verified},\\
-1, & \text{if the allowed action set is certified empty},\\
0,  & \text{if no escape is found within the prescribed search budget}.
\end{cases}
\label{eq:value-target}
\end{equation}
The corresponding loss is
\begin{equation}
\mathcal L_{\rm value}(s)
=
-\frac{1+z}{2}\log\frac{1+V(s)}{2}
-\frac{1-z}{2}\log\frac{1-V(s)}{2}.
\label{eq:curriculum-value-loss}
\end{equation}
A target of $z=0$ indicates that the search did not find a successful simplification within its budget, rather than establishing that no successful path exists. No value target is assigned to intermediate states, previously verified paths, or searches terminated by a resource limit before a valid outcome is obtained.

The policy and value losses are combined in the total training objective,
\begin{equation}
\mathcal L(s)
=
\mathcal L_{\rm policy}(s)
+
\lambda_v\mathcal L_{\rm value}(s)
+
\lambda_e
\sum_{a\in\mathcal A(s)}
p_\theta(a|s)\log p_\theta(a|s),
\label{eq:curriculum-total-loss}
\end{equation}

where $\mathcal L_{\rm policy}=\mathcal L_{\rm mass}$ for supervision from verified paths and $\mathcal L_{\rm policy}=\mathcal L_{\rm visit}$ for successful MCTS searches. The value term is omitted when no value target is available. The final term encourages the network to maintain a broader distribution over possible transformations. For the standard curriculum training, we use $\lambda_v=0.25$ and $\lambda_e=0.001$.

The GNN's model is trained from scratch on curriculum examples where a sequence of transformations escapes a plateau, using observed gains to supervise pairwise candidate ranking and per-candidate gain predictions, and is then refined on paths generated by iterative MCTS self-play.

\subsection{Curriculum workflow and search-generated supervision}
\label{sec:curriculum-workflow}

Training is organised into a sequence of courses of increasing difficulty. Each course specifies the number of particles, the allowed algebraic transformations, the target bridge depth, and limits on expression size. The examples are divided into training, validation, and test sets. The training set provides data for learning, the validation set is used to evaluate the neural network and determine when to advance to the next course, and the test set is reserved for final evaluation. All training examples are checked by replaying their simplification paths to verify that the transformations are algebraically correct.

Once the training data are prepared, learning proceeds in successive rounds. In each round, the GNN-MCTS searches on the training expressions. Successful searches generate additional training data through the visit distributions defined in Eq.~(\ref{eq:policy-target}). Previously verified simplification paths can also provide training data through Eq.~(\ref{eq:loss}), particularly when GNN-MCTS does not find a successful path.

The training data collected during each round are then used to update the GNN. To prevent longer simplification paths from receiving excessive weight, training samples from the same expression are averaged before contributing to the loss. The updated network is compared with the previous network on the same validation examples. If the updated network satisfies the selection criteria, it replaces the previous one; otherwise, the previous network is retained.

After this evaluation, we determine whether training can advance to a more difficult course. This depends on the training coverage and validation performance achieved on the current course. Training may therefore advance even when the latest network update is not accepted. The test set is evaluated only after the network for the current course has been selected.

The criteria for accepting network updates and advancing to the next course can be configured by the user. The settings used in our calculations are given in Appendix~\ref{app:search-settings}.

To speed up training, multiple CPU workers can perform MCTS searches in parallel, while the GNN is trained separately on a CPU or GPU. The same fixed network guides all searches within a training round, and its parameters are updated only after the search results have been collected. Training can also be saved and resumed if interrupted.

The training workflow is also tested end to end on small
certified tasks. These tests cover model selection, course
completion, and recovery from interrupted runs. Under the
same numerical configuration, resumed training is compared
with uninterrupted training. The workflow is also tested
on both CPU and CUDA.

\subsection{Dependencies and reproducibility}
\label{sec:dependencies}

Table~\ref{tab:dependencies} lists the software versions used for the calculations presented in this paper.

\begin{table}[t]
\centering

\centering
\small
\begin{tabular}{llp{0.53\textwidth}}
\hline
Program & Version & Role \\
\hline
Python & 3.10.19 ($\ge 3.10$) & data preparation, training, search, and replay \\
\texttt{python-flint} & 0.9.0 ($\ge 0.6.0$) & exact rational and polynomial algebra for spinor-basis reduction \\
PyTorch & 2.3.0 ($\ge 2.0.0$) & neural-network training and evaluation (CPU, CUDA, ROCm, MPS) \\
NumPy & 1.23.5 & numerical arrays in historical Laurent benchmarks \\
FeynArts & 3.12 (optional) & generation of test gluon tree diagrams \\
FeynCalc & 10.2.1 (optional) & colour projection and spinor-helicity conversion of test inputs \\
Wolfram Kernel & 10+ (optional) & external diagram generation and auxiliary checks \\
\hline
\end{tabular}
\caption[Software environment used for the calculations and public release]{Software environment used for the calculations and public release.}
\label{tab:dependencies}
\end{table}

The current package supports Python~3.10 or newer. Neural-network training requires NumPy and PyTorch, while the symbolic computations and non-learned search can run without PyTorch. CUDA is optional, and compatible neural-network checkpoints can also be evaluated on the CPU.

The repository provides \texttt{requirements.txt} and \texttt{pyproject.toml} for managing dependencies, together with separate CPU and CUDA environment files. These environment files are intended for development and do not reproduce the exact software versions used for the calculations in Table~\ref{tab:dependencies}. The installation procedure is described in the following section.

\section{Applications and examples}
\label{sec:applications}

In this section, we demonstrate the capabilities of the codebase through applications to scattering amplitudes and unitarity cuts of loop amplitudes. These examples cover different particle multiplicities and algebraic structures, illustrating how the simplification methods can be applied to increasingly complex expressions.

\subsection{Five-gluon amplitudes}
\label{subsec:five-gluon}

  We consider colour-ordered five-gluon tree amplitudes in massless Yang--Mills theory. The Feynman diagrams are generated using FeynArts, while FeynCalc is used to evaluate the diagrams and convert the results into spinor-helicity expressions. We study three helicity configurations: MHV $(-+-++)$, anti-MHV $(+-+--)$, and single-minus $(-++++)$, which should vanish at tree level.

\begin{figure}[htb]
\centering
\includegraphics[width=0.90\linewidth]{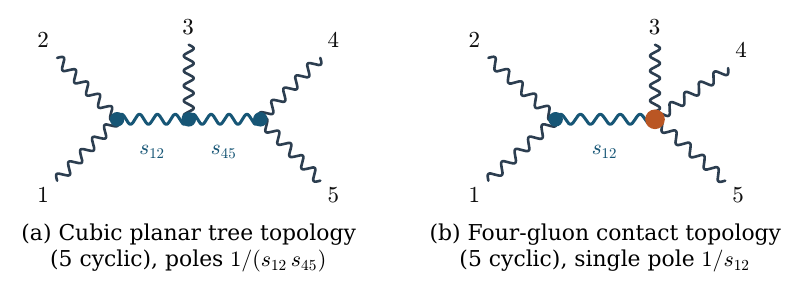}
\caption[Representative colour-ordered five-gluon tree Feynman topologies]{Representative colour-ordered five-gluon tree Feynman diagram topologies for the MHV amplitude $A_5^{\mathrm{MHV}}(1^-,2^+,3^-,4^+,5^+)$: (a)~cubic tree topology and (b)~four-gluon contact topology, whose sum yields the 60-term spinor-helicity expression in Eq.~(\ref{eq:five-gluon-example}) under reference choice~(a).}
\label{fig:five-gluon-feynman}
\end{figure}

To test the simplification algorithm on different algebraic representations of the same amplitudes, we use two choices of polarization reference momenta. For each external gluon with momentum $p_i$ and helicity $h_i$, the polarization vector $\epsilon^\mu_{h_i}(p_i,q_i)$ depends on an auxiliary lightlike reference momentum $q_i$. Different choices of $q_i$ change the intermediate spinor-helicity expressions but leave the physical amplitude unchanged. We consider
\begin{equation}
\begin{aligned}
\text{(a)}\quad &(q_1,q_2,q_3,q_4,q_5)=(p_2,p_3,p_4,p_5,p_1),\\
\text{(b)}\quad &(q_1,q_2,q_3,q_4,q_5)=(p_3,p_4,p_5,p_1,p_2),
\end{aligned}
\label{eq:reference-choices}
\end{equation}
where $p_i$ denotes the momentum of gluon $i$. The resulting expressions have different initial numbers of terms, as shown in Table~\ref{tab:reference-momenta}.

\begin{table}[t]
\centering
\begin{tabular}{lccc}
\hline
Reference choice & MHV & anti-MHV & single-minus \\
\hline
(a) & 60 & 60 & 145 \\
(b) & 340 & 340 & 315 \\
\hline
\end{tabular}
\caption{Input term counts for reference choices (a) and (b) in
Eq.~\ref{eq:reference-choices}.}
\label{tab:reference-momenta}

\end{table}

The six expressions are independently checked using Ward identities before simplification. None of them is used for training or validation, and their compact forms are not provided to the simplification algorithm.

As a concrete representative of this class (corresponding to the diagrams in Fig.~\ref{fig:five-gluon-feynman}), the 60-term MHV $(-+-++)$ input under reference choice~(a) takes the form
{\small
\begin{equation}
\begin{aligned}
A_5^{\mathrm{MHV}}(1^-,2^+,3^-,4^+,5^+)
&= \frac{4\langle 13\rangle\langle 14\rangle\langle 35\rangle^2[24][25][45]}{\langle 12\rangle\langle 15\rangle\langle 23\rangle\langle 34\rangle\langle 45\rangle[12]^2[34]}
 + \frac{4\langle 13\rangle\langle 14\rangle\langle 34\rangle\langle 35\rangle[24]^2}{\langle 12\rangle\langle 15\rangle\langle 23\rangle\langle 45\rangle^2[12]^2}
 + \underbrace{\cdots}_{56\text{ terms}} \\
&\quad + \frac{4\langle 15\rangle\langle 34\rangle[24]^2[25]}{\langle 23\rangle\langle 45\rangle^2[12][23][34]}
 + \frac{4\langle 34\rangle[24]^2[25][45]}{\langle 23\rangle\langle 45\rangle[12][15][23][34]} \\
&= \frac{8\langle 13\rangle^4}{\langle 12\rangle\langle 15\rangle\langle 23\rangle\langle 34\rangle\langle 45\rangle}.
\end{aligned}
\label{eq:five-gluon-example}
\end{equation}
}

Greedy simplification reduces all six expressions but does not reach their known compact forms. Adding GNN-MCTS leads to further reductions in every case. For reference choice~(a), the MHV and anti-MHV amplitudes are reduced to a single term, while the single-minus amplitude vanishes, as expected. These searches stop upon reaching their simplification goals. For reference choice~(b), GNN-MCTS also improves the results, but the searches stop when the computational budget is exhausted, before reaching the compact forms. In this five-point local-search evaluation, the computational budget is fixed at 24 MCTS simulations per plateau, a search depth of 3 actions, a peak growth limit of 3 additional terms above the plateau, at most 16 plateau episodes, and a time limit of 3,600~s per run. When the full direct pipeline (grouped contractions combined with spinor-basis reduction) is enabled instead, all six five-gluon inputs reduce directly to their single-term or vanishing forms in $0.03\text{--}0.44$~s with zero neural-network evaluations. The results are summarised in Table~\ref{tab:feyncalc}.

\begin{table}[htb]
\centering
\small
\setlength{\tabcolsep}{4.5pt}
\begin{tabular}{llccl}
\hline
Helicity & Ref. & Initial terms &
\shortstack{Direct\\simplification}  & Stopping reason \\
\hline
MHV $(-+-++)$ & (a) & 60  & 1  & Goal reached \\
MHV $(-+-++)$ & (b) & 340 & 1 & Goal reached \\
anti-MHV $(+-+--)$ & (a) & 60  & 1 & Goal reached \\
anti-MHV $(+-+--)$ & (b) & 340 & 1  & Goal reached \\
single-minus $(-++++)$ & (a) & 145 & 0  & Goal reached \\
single-minus $(-++++)$ & (b) & 315 & 0  & Goal reached \\
\hline
\end{tabular}
\caption{Number of terms before and after simplification for the six five-gluon tree amplitudes under the default pipeline (400~s time limit). Reference choices (a) and (b) are defined in Eq.~(\ref{eq:reference-choices}).}
\label{tab:feyncalc}
\end{table}

\subsection{A non-monotonic simplification path}

To illustrate how GNN-MCTS can overcome the limitations of direct simplification, we consider a five-gluon example constructed by applying algebraic identities to the compact MHV amplitude
\begin{equation}
A_{\mathrm{MHV}}=-\frac{\langle12\rangle^3}
{\langle15\rangle\langle23\rangle\langle34\rangle\langle45\rangle}.
\label{eq:compact-mhv-example}
\end{equation}
By applying these identities in the expanding direction, we obtain an equivalent expression containing 100 terms, which serves as the input for our simplification algorithm.

Explicitly, the 100-term input expression is
\begin{equation}
\begin{aligned}
E_{100}
&= \frac{\langle 12\rangle\langle 14\rangle\langle 23\rangle[13][24][34][45]}{\langle 13\rangle\langle 15\rangle\langle 24\rangle\langle 35\rangle[12][14][15][23]}
 + \frac{\langle 12\rangle\langle 14\rangle\langle 23\rangle[24][45]}{\langle 13\rangle\langle 15\rangle\langle 34\rangle\langle 35\rangle[12][15]}
 + \underbrace{\cdots}_{96\text{ terms}} \\
&\quad + \frac{\langle 23\rangle^2[13][24][34][35]}{\langle 24\rangle\langle 35\rangle\langle 45\rangle[12]^2[14][45]}
 - \frac{\langle 23\rangle^2[23][34][35]}{\langle 24\rangle\langle 35\rangle\langle 45\rangle[12]^2[45]}.
\end{aligned}
\label{eq:public100-input}
\end{equation}

This example serves as a demo of plateau escape when spinor-basis reduction is disabled so that only local algebraic identities are applied as greedy simplification. Under this local setting, direct simplification first reduces the expression from 100 to 11 terms:
\begin{equation}
100\rightarrow41\rightarrow28\rightarrow18\rightarrow16
\rightarrow14\rightarrow13\rightarrow12\rightarrow11.
\label{eq:closure100}
\end{equation}

At this point, local direct simplification cannot find any further reduction. A non-greedy depth-two search, however, identifies a two-step transformation sequence,

\begin{equation}
11\rightarrow12\rightarrow11,
\end{equation}
which temporarily increases the number of terms before reaching a different 11-term expression. Showing only the affected terms, the first step applies momentum conservation, $\langle12\rangle[24]=-\langle13\rangle[34]+\langle15\rangle[45]$, to split one plateau term into two ($11\to 12$):
\begin{equation}
-\frac{\langle12\rangle^3[15][24]}{\langle13\rangle\langle24\rangle\langle35\rangle\langle45\rangle[12][45]}
=
-\frac{\langle12\rangle^2\langle15\rangle[15]}{\langle13\rangle\langle24\rangle\langle35\rangle\langle45\rangle[12]}
+\frac{\langle12\rangle^2[15][34]}{\langle24\rangle\langle35\rangle\langle45\rangle[12][45]}.
\end{equation}
The second step applies the square-bracket Schouten identity, $[13][25]=[12][35]+[15][23]$, to another term of the plateau so that one piece cancels the second term produced in Step~1 ($12\to 11$):
\begin{equation}
-\frac{\langle12\rangle^2[13][25][34]}{\langle24\rangle\langle35\rangle\langle45\rangle[12][23][45]}
+\frac{\langle12\rangle^2[15][34]}{\langle24\rangle\langle35\rangle\langle45\rangle[12][45]}
=
-\frac{\langle12\rangle^2[34][35]}{\langle24\rangle\langle35\rangle\langle45\rangle[23][45]}.
\end{equation}
Multiplying the second term by $[23]/[23]$ puts both terms over a common denominator, and the Schouten identity reduces the numerator combination to $[15][23]-[13][25]=-[12][35]$, cancelling the factor $[12]$.

Unlike the original plateau, both newly formed terms now share denominator structures with other existing terms in the 11-term expression: one immediately combines via the square-bracket Schouten identity $[14][35]=[15][34]+[13][45]$ ($11\to 10$) and the other via momentum conservation $\langle21\rangle[14]+\langle23\rangle[34]+\langle25\rangle[54]=0$ ($10\to 9$), allowing direct simplification to continue all the way to one term:
\begin{equation}
11\rightarrow9\rightarrow7\rightarrow5\rightarrow3
\rightarrow2\rightarrow1.
\label{eq:bridge100}
\end{equation}

The final expression agrees with the compact MHV amplitude in Eq.~(\ref{eq:compact-mhv-example}). This example serves purely as a demo of how non-greedy search escapes local plateaus; with the current codebase, full direct simplification including spinor-basis reduction reduces Eq.~(\ref{eq:public100-input}) directly to one term in $0.06$~s, and the current graph Transformer model of the GNN-MCTS achieve stronger plateau escape under the same controlled local-search setting.

\subsection{A larger factorized-rational expression}
\label{subsec:rational-results}

Unlike the preceding Laurent-polynomial examples, expressions with multi-term polynomial denominators require the factorized rational representation of Sec.~\ref{sec:representation}. To illustrate this, we construct a five-gluon colour-ordered tree amplitude $A_5^{\mathrm{MHV}}(1^-,2^-,3^+,4^+,5^+)$ via Berends--Giele recursion~\cite{Berends:1987me}, choosing each external polarization reference spinor as a linear combination of two other external spinors rather than a single external momentum:
\[
\begin{aligned}
|q_1]       &= |2]-2|3],                  & |q_2]       &= 3|3]-|5],\\
|q_3\rangle &= |4\rangle-2|5\rangle,      & |q_4\rangle &= 2|1\rangle+5|2\rangle,\\
|q_5\rangle &= |1\rangle+3|4\rangle.      &             &
\end{aligned}
\]
Before direct simplification and search begin, a preprocessing step automatically identifies negative powers of multi-term polynomial denominators, normalises each factor to unit leading coefficient, and groups all terms sharing the same multi-term denominator into one rational block. Here, every diagram shares the denominators $[1q_1][2q_2]\langle q_3\,3\rangle\langle q_4\,4\rangle\langle q_5\,5\rangle = -6D_5$, so $D_5$ is automatically separated as a common denominator (with the overall factor $-1/6$ absorbed into the numerator). After initial local simplification of the numerator, we obtain
{\small
\begin{equation}
\begin{aligned}
E_{579}
&= \frac{1}{D_5}\!\left[
  \frac{2\langle 12\rangle\langle 13\rangle\langle 14\rangle\langle 24\rangle[13][24][35]^2}{\langle 15\rangle\langle 23\rangle[15][23]}
  + \underbrace{\cdots}_{577\text{ terms}}
  - \frac{5\langle 25\rangle^2\langle 34\rangle[23][35]^2}{\langle 45\rangle[12]}
\right], \\
D_5 &= \big(\langle 14\rangle+\tfrac{5}{2}\langle 24\rangle\big)\big(\langle 15\rangle+3\langle 45\rangle\big)\big(\langle 34\rangle-2\langle 35\rangle\big)\big([12]-2[13]\big)\big([23]-\tfrac{1}{3}[25]\big).
\end{aligned}
\label{eq:rational579-input}
\end{equation}
}
The five linear factors in $D_5$ are common to all 579 terms, while the remaining single-bracket denominators are encoded as negative powers in the Laurent monomials.

When spinor-basis reduction is disabled, alternating GNN-MCTS with direct simplification reduces Eq.~(\ref{eq:rational579-input}) via
\begin{equation}
579\rightarrow430\rightarrow367\rightarrow108
\rightarrow92\rightarrow88\rightarrow59
\rightarrow45\rightarrow42\rightarrow41\rightarrow1,
\label{eq:579}
\end{equation}
where GNN-MCTS drives the reductions $579\to430\to367$, $108\to92\to88\to59$, and $45\to42\to41\to1$, while direct simplification performs the contractions $367\to108$ and $59\to45$, cancelling all five linear factors of $D_5$ along the way. With spinor-basis reduction enabled in the current default pipeline, Eq.~(\ref{eq:rational579-input}) collapses directly from 579 terms to one term in $0.33$~s with zero neural-network evaluations. In both cases, the final result agrees with the compact MHV amplitude in Eq.~(\ref{eq:compact-mhv-example}).

This example demonstrates that the simplification framework can also handle expressions with more general denominator structures, providing a basis for future applications to higher particle multiplicities.

\subsection{Six-gluon tree amplitudes}
\label{subsec:six-gluon}

\begin{figure}[htb]
\centering
\includegraphics[width=0.80\linewidth]{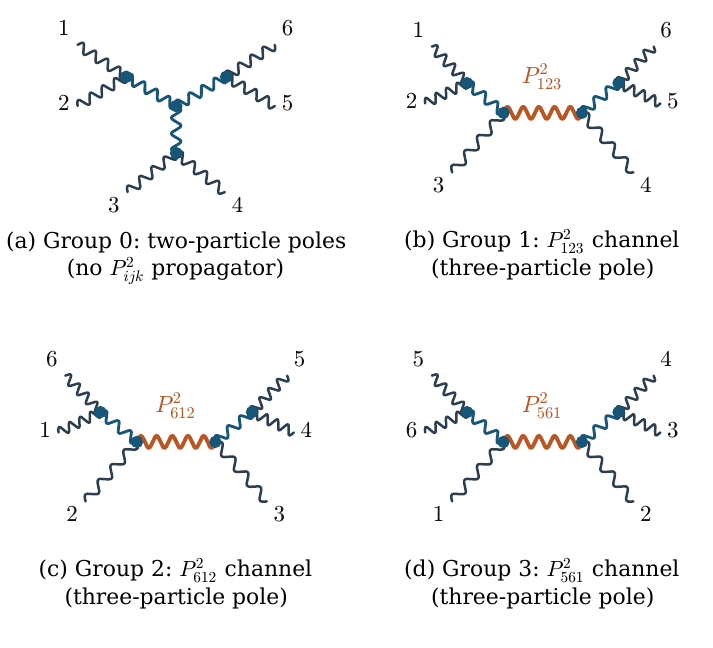}
\caption[Colour-ordered six-gluon Feynman propagator-channel groups]{Colour-ordered six-gluon tree Feynman propagator-channel topologies common to all five helicity configurations in Table~\ref{tab:six-nmhv}: (a)~Group~0 (two-particle propagators only), and (b)--(d)~Groups~1--3 carrying the three cyclic three-particle propagator poles $P_{123}^2$, $P_{612}^2$, and $P_{561}^2$ (highlighted in orange).}
\label{fig:six-gluon-feynman}
\end{figure}

At six particles, three-particle propagator denominators such as $P_{123}^2$ cannot be written as single spinor brackets, so Feynman-diagram expressions split across several multi-term denominator groups and cancellations must occur both inside and across groups. We test the simplifier on five colour-ordered six-gluon tree amplitudes generated with FeynArts and FeynCalc---one MHV configuration ($--++++$) and all four distinct next-to-maximally-helicity-violating (NMHV; three negative and three positive helicities) configurations ($---+++$, $--+-++$, $--++-+$, and $-+-+-+$)---without providing any amplitude templates, known on-shell recursion formulas, or target expressions. Fig.~\ref{fig:six-gluon-feynman} shows the four colour-ordered Feynman propagator-channel topologies corresponding directly to the four denominator groups shared by all five amplitudes in Table~\ref{tab:six-nmhv}.

\textbf{MHV amplitude.} Corresponding directly to the four propagator-channel groups in Fig.~\ref{fig:six-gluon-feynman}(a)--(d), and denoting $S_{ijk}=-P_{ijk}^2=\langle ij\rangle[ij]+\langle ik\rangle[ik]+\langle jk\rangle[jk]$, the full Feynman-diagram six-gluon MHV input (3,033 terms, row~1 of Table~\ref{tab:six-nmhv}) splits into $554+837+749+893$ terms across Groups~0--3:
{\small
\begin{equation}
\begin{aligned}
&A_6^{\mathrm{MHV}}(1^-,2^-,3^+,4^+,5^+,6^+) \\
&\quad = \left[\frac{\langle 12\rangle\langle 13\rangle\langle 24\rangle[36][45]}{4\langle 16\rangle\langle 23\rangle\langle 34\rangle\langle 45\rangle\langle 56\rangle[12][56]}
 + \underbrace{\cdots}_{552\text{ terms}}
 + \frac{\langle 25\rangle[25][34]}{4\langle 34\rangle\langle 56\rangle^2[12]^2}\right] \\
&\quad + \frac{1}{S_{123}}\!\left[\frac{\langle 12\rangle\langle 13\rangle\langle 14\rangle\langle 24\rangle[13][24][36][45]}{2\langle 16\rangle\langle 23\rangle\langle 34\rangle\langle 45\rangle\langle 56\rangle[12][23][56]}
 + \underbrace{\cdots}_{835\text{ terms}}
 - \frac{\langle 24\rangle\langle 35\rangle^2[23][34][35]}{8\langle 34\rangle\langle 45\rangle\langle 56\rangle^2[12]^2}\right] \\
&\quad + \frac{1}{S_{612}}\!\left[\frac{\langle 12\rangle\langle 14\rangle\langle 35\rangle\langle 46\rangle[34][36]}{2\langle 16\rangle\langle 34\rangle\langle 45\rangle^2\langle 56\rangle[12]}
 + \underbrace{\cdots}_{747\text{ terms}}
 + \frac{\langle 25\rangle\langle 45\rangle[25][45][56]}{4\langle 34\rangle^2\langle 56\rangle[12]^2}\right] \\
&\quad + \frac{1}{S_{561}}\!\left[\frac{\langle 12\rangle\langle 13\rangle\langle 24\rangle\langle 25\rangle\langle 26\rangle[24][26][35]}{2\langle 16\rangle\langle 23\rangle\langle 34\rangle\langle 45\rangle\langle 56\rangle^2[12][56]}
 + \underbrace{\cdots}_{891\text{ terms}}
 - \frac{\langle 15\rangle^2\langle 24\rangle^2[15][24][34]}{4\langle 23\rangle\langle 34\rangle\langle 45\rangle\langle 56\rangle^2[12][23]}\right] \\
&\quad = -\frac{\langle 12\rangle^3}{\langle 16\rangle\langle 23\rangle\langle 34\rangle\langle 45\rangle\langle 56\rangle}.
\end{aligned}
\label{eq:six-gluon-mhv-example}
\end{equation}
}

Grouping terms that share each multi-term propagator denominator in Eq.~(\ref{eq:six-gluon-mhv-example}) and applying Schouten and momentum identities within each group reduces the expression from 3,033 to 666 terms in eight verified steps; spinor-basis reduction then cancels the remaining common factors to the single-term Parke--Taylor form in nine total steps with zero neural-network evaluations ($7.0$~s in total, with $3.6$~s for independent verification).

\textbf{NMHV amplitudes.} Unlike the MHV amplitude in Eq.~(\ref{eq:six-gluon-mhv-example}), compact forms of the four six-gluon NMHV helicity configurations remain sums of multiple non-monomial terms, so global spinor-basis reduction cannot collapse them to a single term. Over the same four propagator-channel groups in Fig.~\ref{fig:six-gluon-feynman}(a)--(d), the 634-term NMHV $---+++$ input (row~2 of Table~\ref{tab:six-nmhv}) illustrates the concrete structure, splitting into $84+151+292+107$ terms:
{\small
\begin{equation}
\begin{aligned}
&A_6^{\mathrm{NMHV}}(1^-,2^-,3^-,4^+,5^+,6^+) \\
&\quad = \left[-\frac{\langle 13\rangle^2\langle 16\rangle\langle 23\rangle[46]^2}{4\langle 12\rangle\langle 14\rangle\langle 15\rangle\langle 34\rangle\langle 56\rangle[12][14][24]}
 + \underbrace{\cdots}_{82\text{ terms}}
 - \frac{\langle 13\rangle^3[34]^2[46]}{4\langle 15\rangle\langle 16\rangle^2\langle 45\rangle[14][16][23][24]}\right] \\
&\quad + \frac{1}{S_{123}}\!\left[-\frac{\langle 13\rangle\langle 16\rangle^2\langle 23\rangle[46]^3}{4\langle 12\rangle\langle 14\rangle\langle 15\rangle\langle 56\rangle[12][14][24]}
 + \underbrace{\cdots}_{149\text{ terms}}
 + \frac{\langle 36\rangle[45][46]^3}{2\langle 45\rangle[12][14][24][34]}\right] \\
&\quad + \frac{1}{S_{612}}\!\left[-\frac{\langle 13\rangle\langle 15\rangle^2\langle 23\rangle[45]^2[56]}{4\langle 12\rangle\langle 14\rangle\langle 16\rangle\langle 45\rangle[12][14][24]}
 + \underbrace{\cdots}_{290\text{ terms}}
 + \frac{\langle 13\rangle^4\langle 25\rangle[35][45][46]}{4\langle 14\rangle\langle 15\rangle\langle 16\rangle^2\langle 34\rangle[14][16][24]}\right] \\
&\quad + \frac{1}{S_{561}}\!\left[-\frac{\langle 12\rangle\langle 13\rangle\langle 16\rangle[46]^2}{2\langle 14\rangle\langle 15\rangle\langle 56\rangle[14][23]}
 + \underbrace{\cdots}_{105\text{ terms}}
 - \frac{\langle 13\rangle^4[34]^2[35][46]}{4\langle 14\rangle\langle 15\rangle\langle 16\rangle^2[14][16][23][24]}\right].
\end{aligned}
\label{eq:six-gluon-nmhv-example}
\end{equation}
}
Table~\ref{tab:six-nmhv} summarises the simplification results for all five six-gluon amplitudes. For the four NMHV configurations ($3{,}534$ terms in total), direct simplification first reduces the expressions to 700 terms combined. Continuing from those same intermediate expressions under a budget of up to 7,200~s and 8,192 root visits (with actual visit counts differing between methods), GNN-MCTS removes 169 further terms to reach 531 terms in total, compared with 610 terms for uniform MCTS. In a separate equal-visit check of 256 root visits from identical post-direct plateaus (611 terms combined), GNN-MCTS also outperforms uniform MCTS (603 versus 610 terms), including a verified non-monotonic path $189\to 190\to 188\to 187$ on the $-+-+-+$ configuration. These results confirm that MCTS provides genuine further reductions beyond direct simplification on multi-term six-gluon amplitudes; every result passes independent verification without using amplitude templates, while global minimality is not claimed.

\begin{table}[!htbp]
\centering
\small
\setlength{\tabcolsep}{6.0pt}
\begin{tabular}{lrrrr}
\hline
Configuration & \shortstack{Input\\terms} & \shortstack{After\\direct} & \shortstack{After\\GNN-MCTS} & \shortstack{Uniform MCTS\\control} \\
\hline
MHV $--++++$ (Eq.~\ref{eq:six-gluon-mhv-example}) & 3,033 & 1 & -- & -- \\
\hline
NMHV $---+++$ (Eq.~\ref{eq:six-gluon-nmhv-example}) & 634 & 82 & \textbf{74} & 76 \\
NMHV $--+-++$ & 879 & 190 & \textbf{138} & 163 \\
NMHV $--++-+$ & 1,224 & 236 & \textbf{164} & 182 \\
NMHV $-+-+-+$ & 797 & 192 & \textbf{155} & 189 \\
\hline
\textbf{NMHV total} & \textbf{3,534} & \textbf{700} & \textbf{531} & 610 \\
\hline
\end{tabular}
\caption[Simplification of colour-ordered six-gluon tree amplitudes]{Template-free simplification of colour-ordered six-gluon tree amplitudes over the four denominator groups of Fig.~\ref{fig:six-gluon-feynman}. For the four NMHV configurations, GNN-MCTS and uniform MCTS start from the same post-direct expressions (column~3) under a budget of up to 7,200~s and 8,192 root visits; all results are independently verified.}
\label{tab:six-nmhv}
\end{table}
\FloatBarrier

\subsection{One- and two-loop cut example}
\label{subsec:loop-cut-examples}

We now investigate whether the neural network trained on tree-level expressions can also simplify expressions arising in loop calculations. Generalized unitarity cuts provide a natural test, since they are constructed from products of on-shell tree amplitudes, to which the same spinor-helicity identities apply.

\begin{figure}[!htbp]
\centering
\includegraphics[width=0.92\linewidth]{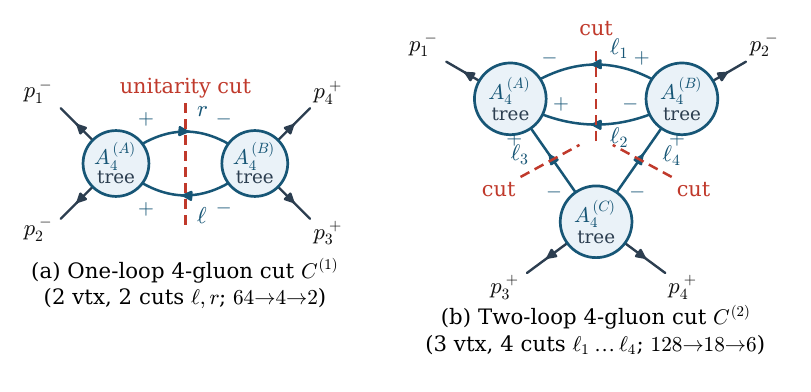}
\caption{Cut topologies for the one- and two-loop four-gluon examples. Each circle denotes an on-shell tree amplitude $A_4$, internal curves denote cut propagators with momenta $\ell_i$, and dashed vertical lines indicate the unitarity cuts.}
\label{fig:loop-cut-graphs}
\end{figure}

We consider one- and two-loop four-gluon cuts in massless Yang--Mills theory, shown in Fig.~\ref{fig:loop-cut-graphs}. The one-loop example consists of two four-point tree amplitudes connected by two cut propagators, while the two-loop example~\cite{Bern:1997nh} consists of three four-point tree amplitudes connected by four cut propagators. To test transfer across regimes, these two cuts are simplified using a neural network trained on tree-level examples without loop-level retraining.

Here, Fig.~\ref{fig:loop-cut-graphs}(a) corresponds to the 64-term product $C^{(1)}=A_4^{(A)}\times A_4^{(B)}$ (row~1 of Table~\ref{tab:loop-cut-examples}),
\begin{equation}
\begin{aligned}
C^{(1)}
&= \underbrace{\left[-\frac{\langle 1\ell\rangle\langle 2r\rangle[2\ell][\ell r]}{4\langle 1r\rangle\langle \ell r\rangle[12]^2}
   + \underbrace{\cdots}_{6\text{ terms}}
   - \frac{\langle 12\rangle[1\ell][2r]}{4\langle \ell r\rangle[12]^2}\right]}_{A_4^{(A)}\;(8\text{ terms})}
   \times
   \underbrace{\left[-\frac{\langle 3\ell\rangle\langle 4r\rangle[34]}{4\langle 34\rangle^2[\ell r]}
   + \underbrace{\cdots}_{6\text{ terms}}
   - \frac{\langle \ell r\rangle[34]}{2\langle 34\rangle[\ell r]}\right]}_{A_4^{(B)}\;(8\text{ terms})} \\
&= \frac{\langle 1\ell\rangle\langle 2r\rangle\langle 3\ell\rangle\langle 4r\rangle[2\ell][34]}{16\langle 1r\rangle\langle 34\rangle^2\langle \ell r\rangle[12]^2}
 + \underbrace{\cdots}_{62\text{ terms}}
 + \frac{\langle 12\rangle[1\ell][2r][34]}{8\langle 34\rangle[12]^2[\ell r]},
\end{aligned}
\label{eq:one-loop-example}
\end{equation}
while Fig.~\ref{fig:loop-cut-graphs}(b) corresponds to the 128-term product $C^{(2)}=A_4^{(A)}\times A_4^{(B)}\times A_4^{(C)}$ (row~2 of Table~\ref{tab:loop-cut-examples}):
\begin{equation}
\begin{aligned}
C^{(2)}
&= -\frac{\langle 1\ell_2\rangle\langle 2\ell_2\rangle^2\langle 3\ell_3\rangle\langle 4\ell_4\rangle\langle \ell_1\ell_3\rangle[34][\ell_1\ell_2][\ell_1\ell_4]^2[\ell_2\ell_3]}{32\langle 1\ell_3\rangle\langle 2\ell_4\rangle\langle 34\rangle^2\langle \ell_1\ell_2\rangle\langle \ell_2\ell_3\rangle[1\ell_1]^2[2\ell_1][\ell_2\ell_4][\ell_3\ell_4]}
 + \underbrace{\cdots}_{126\text{ terms}} \\
&\quad + \frac{\langle 1\ell_1\rangle\langle 2\ell_2\rangle^3\langle \ell_3\ell_4\rangle[1\ell_2][34][\ell_1\ell_3][\ell_1\ell_4]}{16\langle 2\ell_1\rangle\langle 2\ell_4\rangle\langle 34\rangle\langle \ell_1\ell_2\rangle\langle \ell_2\ell_3\rangle[1\ell_1]^2[2\ell_1][\ell_3\ell_4]}.
\end{aligned}
\label{eq:two-loop-example}
\end{equation}

Here and in the next subsection, the number of terms is counted after expanding numerators and collecting identical summands while keeping denominator factors factorised.

To examine whether GNN-MCTS can overcome the limitations of local algebraic simplification, we disable spinor-basis reduction and polynomial factorisation in these examples. This allows us to isolate the contribution of the search when direct simplification reaches a plateau. Both runs use the same search budget (up to 128 MCTS simulations, depth~6, and a 240~s time limit) and stop once the term count is reduced to at most half of the post-direct plateau.

For the one-loop four-gluon cut, direct simplification reduces the expression from 64 to 4 terms. GNN-MCTS then finds a momentum-conservation transformation that preserves the number of terms but enables further cancellations, allowing direct simplification to continue and reach 2 terms.

A similar result is obtained for the two-loop four-gluon cut. Direct simplification first reduces the expression from 128 to 18 terms. GNN-MCTS identifies a transformation that initially leaves the term count unchanged but enables further reduction to 6 terms. Both searches reach their prescribed simplification goals, and the results are verified symbolically. The results are summarised in Table~\ref{tab:loop-cut-examples}.

These examples demonstrate that a neural network trained on tree-level expressions can also guide the simplification of loop-level unitarity cuts. When spinor-basis reduction is enabled, however, both examples can be reduced directly to a single term. The results therefore illustrate the ability of GNN-MCTS to overcome local plateaus, rather than an advantage over the full direct-simplification procedure.

\begin{table}[!htbp]
\centering
\small
\setlength{\tabcolsep}{5.0pt}
\begin{tabular}{lrrrrl}
\hline
Cut & \shortstack{Input\\terms} & \shortstack{After\\direct} &
\shortstack{After\\GNN-MCTS} & \shortstack{GNN\\evaluations} &
\shortstack{Stopping\\condition} \\
\hline
One loop, four gluons & 64 & 4 & 2 & 3 & Goal reached ($\le 2$ terms) \\
Two loops, four gluons & 128 & 18 & 6 & 11 & Goal reached ($\le 9$ terms) \\
\hline
\end{tabular}
\caption[Simplification results for the one- and two-loop four-gluon cut expressions]{Simplification results for the one- and two-loop four-gluon cut expressions (search budget: 128 MCTS simulations, depth~6, 240~s time limit). Both results are verified symbolically.}
\label{tab:loop-cut-examples}
\end{table}

\FloatBarrier

\subsection[Three-loop five-point cut examples]{Three-loop five-point cut examples}
\label{subsec:three-loop-cut}

\begin{figure}[!htbp]
\centering
\includegraphics[width=0.88\linewidth]{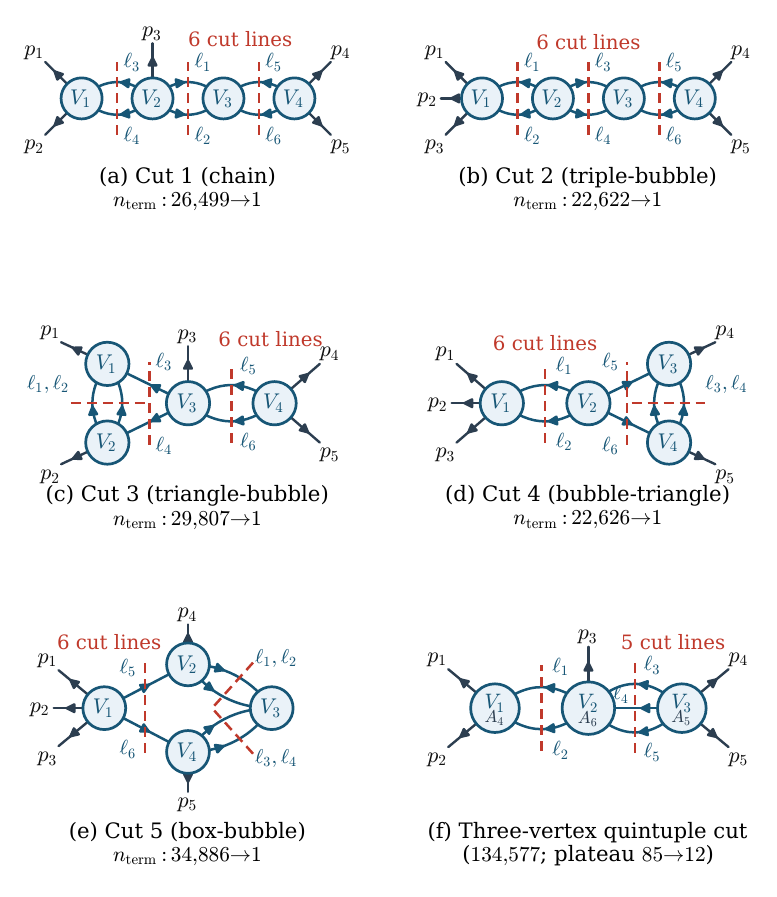}
\caption[Three-loop five-point generalised unitarity cut topologies]{Three-loop five-point generalised unitarity cut topologies from Ref.~\cite{Cai:2026cay}: (a)--(e)~the five four-vertex, six-cut-line cuts (Table~\ref{tab:three-loop-direct}) and (f)~the three-vertex, five-cut-line quintuple cut $A_4\times A_6\times A_5$ (Table~\ref{tab:three-loop-cut}).}
\label{fig:list2}
\end{figure}

We finally test our framework on six large multi-relation rational expressions from a three-loop five-point calculation~\cite{Cai:2026cay} (Fig.~\ref{fig:list2}). All six cuts correspond to the five-gluon MHV external helicity configuration $(p_1^-, p_2^-, p_3^+, p_4^+, p_5^+)$ (the $-\langle 12\rangle^4$ gluon component of the $\mathcal{N}=4$ super-Yang--Mills MHV superamplitude), while the internal cut momenta $\ell_k$ are summed over the full $\mathcal{N}=4$  supermultiplet and carry zero little-group weight. From the simplification standpoint, these expressions combine tens to hundreds of thousands of terms, multiple coupled vertex momentum-conservation relations, multi-term polynomial denominators, and five free parameters $x_1,\dots,x_5$ representing generalised-gauge freedom in the integrand ansatz of Ref.~\cite{Cai:2026cay} that cancel once momentum conservation is applied. They fall into two groups: five four-vertex cuts (Fig.~\ref{fig:list2}(a)--(e), 22,622--34,886 terms) and one three-vertex cut (Fig.~\ref{fig:list2}(f), 134,577 terms).

\FloatBarrier

For the five four-vertex cuts in Fig.~\ref{fig:list2}(a)--(e), direct simplification alone eliminates all five free parameters and collapses every expression to a single verified term in $126.4\text{--}265.3$~s, as summarised in Table~\ref{tab:three-loop-direct}.

\begin{table}[!htbp]
\centering
\small
\setlength{\tabcolsep}{6.0pt}
\begin{tabular}{lrrrl}
\hline
Cut example & \shortstack{Input\\terms} & \shortstack{Final\\terms} & \shortstack{Wall\\time (s)} & Stopping reason \\
\hline
Four-vertex cut 1 (Fig.~\ref{fig:list2}(a)) & 26,499 & 1 & 179.1 & Goal reached \\
Four-vertex cut 2 (Fig.~\ref{fig:list2}(b)) & 22,622 & 1 & 126.4 & Goal reached \\
Four-vertex cut 3 (Fig.~\ref{fig:list2}(c)) & 29,807 & 1 & 265.3 & Goal reached \\
Four-vertex cut 4 (Fig.~\ref{fig:list2}(d)) & 22,626 & 1 & 146.2 & Goal reached \\
Four-vertex cut 5 (Fig.~\ref{fig:list2}(e)) & 34,886 & 1 & 213.3 & Goal reached \\
\hline
\end{tabular}
\caption[Template-free generic direct simplification on four-vertex three-loop five-point cuts]{Template-free generic direct simplification on the five four-vertex three-loop five-point cuts of Fig.~\ref{fig:list2}(a)--(e). All five free parameters are eliminated and every single-term endpoint is independently verified.}
\label{tab:three-loop-direct}
\end{table}
\FloatBarrier

The three-vertex cut in Fig.~\ref{fig:list2}(f) is harder and starts with 134,577 terms and five free parameters. On the raw input, direct simplification eliminates all five free parameters and reduces the expression to 1,889 terms; rewriting this parameter-free expression in an on-shell $\mathcal{N}=4$ $R$-invariant cut representation (verified for exact algebraic equivalence) then yields an 85-term plateau that direct simplification cannot reduce further. Starting from this 85-term plateau, the historical three-seed GNN-MCTS runs (seeds~0, 1, and~2) all reach the exact same 12-term verified endpoint within a 1,800~s budget (Table~\ref{tab:three-loop-cut}). With the current main GNN, the same 85-term plateau reduces further to 9 verified terms (Table~\ref{tab:local-comparison}).

\begin{table}[!htbp]
\centering
\footnotesize
\setlength{\tabcolsep}{4.8pt}
\begin{tabular}{p{0.31\textwidth}rrp{0.44\textwidth}}
\hline
Stage & \shortstack{Terms\\($n_{\rm term}$)} & \shortstack{Free params} & Outcome and search effort \\
\hline
Raw input (Fig.~\ref{fig:list2}(f)) & 134,577 & 5 & Generic direct eliminates all 5 free parameters within 1,800~s. \\
Pre-reduced plateau & 85 & 0 & Separately prepared parameter-free form; direct simplification stalls. \\
\textbf{After GNN-MCTS} & \textbf{12} & \textbf{0} & \textbf{Reduced from 85 to 12 terms on all 3 independent seeds} (61--142 MCTS sims, 884--1,017 GNN evals; first hit 1,086--1,576~s within 1,800~s cap; replay 0.09~s). \\
\hline
\end{tabular}
\caption[Simplification stages on the three-vertex three-loop five-point cut]{Simplification stages for the three-vertex three-loop five-point cut of Fig.~\ref{fig:list2}(f). Starting from the separately prepared 85-term plateau, GNN-MCTS reliably reaches the same verified 12-term endpoint across all three independent random seeds (seeds~0, 1, and~2: 142/132/61 simulations and 1,017/979/884 neural evaluations).}
\label{tab:three-loop-cut}
\end{table}

\begin{figure}[!htbp]
\centering
\includegraphics[width=0.94\linewidth]{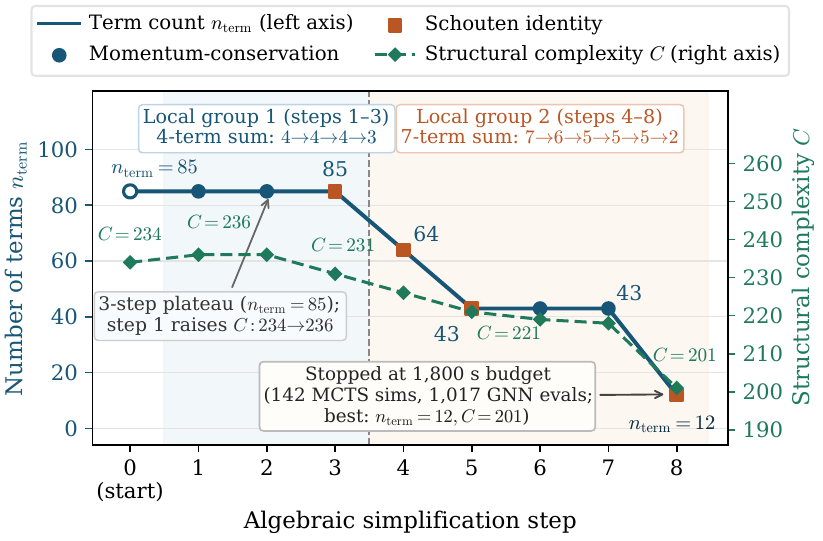}
\caption{Simplification path (seed~0) from the 85-term plateau of the three-vertex three-loop five-point cut from Ref.~\cite{Cai:2026cay}.}
\label{fig:three-loop-term-path}
\end{figure}

The role of GNN-MCTS becomes clearer when examining the simplification path (seed~0) in Fig.~\ref{fig:three-loop-term-path}. Rather than reducing the number of terms immediately, the search begins with three transformations that leave the expression at 85 terms while rearranging it so further cancellations become possible. The term count then drops to 64 and 43, traverses two more flat steps, and reaches the final 12-term expression. Such intermediate steps would be rejected by a purely greedy strategy that accepts only immediate reductions. All transformations along the path are verified symbolically.

\FloatBarrier

\section[Installation and usage]{Installation and usage}
\label{sec:installation-usage}

\subsection{Installation}

The package requires Python~3.10 or later and relies only on standard PyPI dependencies (\texttt{python-flint}, \texttt{torch}, \texttt{platformdirs}, and \texttt{tomli} on Python~$<3.11$). The repository is
\begin{center}
    {\hypersetup{urlcolor=blue}
     \url{https://github.com/zhang1739331757-ai/1_spinor_mcts}}
\end{center}

The source can be obtained and installed in a virtual environment with
\begin{nolinenumbers}
\begin{lstlisting}[
    style=shellcommands,
]
git clone https://github.com/zhang1739331757-ai/1_spinor_mcts spinor-simplify
cd spinor-simplify
python3 -m venv .venv
source .venv/bin/activate
python -m pip install --upgrade pip
python -m pip install .
\end{lstlisting}
\end{nolinenumbers}

The installation, available accelerators (CPU, NVIDIA CUDA, AMD ROCm, or Apple Silicon MPS), presets, and SHA-256 integrity of the bundled checkpoints can be checked with
\begin{nolinenumbers}
\begin{lstlisting}[
    style=shellcommands,
]
spinor-simplify doctor
spinor-simplify list-presets
\end{lstlisting}
\end{nolinenumbers}

For GPU acceleration on NVIDIA CUDA or Linux AMD ROCm, install the matching PyTorch wheel before running \texttt{python -m pip install .}; on macOS Apple Silicon, standard PyPI PyTorch includes Metal MPS support automatically. Optional development and test dependencies are installed with \texttt{python -m pip install '.[dev]'}. Additional platform-specific guidance is provided in \texttt{README.md}.

\subsection{Basic usage}
\label{sec:basic-usage}

The command-line interface accepts spinor-helicity expressions either directly as text via \texttt{--expr} or from a JSON / gzipped-JSON source packet via \texttt{--input}. In text expressions, angle brackets $\langle ij\rangle$ are written as \texttt{<i j>} (or \texttt{<i,j>}) and square brackets $[ij]$ as \texttt{[i j]} (or \texttt{[i,j]}).

A small expression can be simplified directly from the command line:
\begin{nolinenumbers}
\begin{lstlisting}[style=shellcommands,xrightmargin=6pt]
spinor-simplify simplify \
  --expr '<1 2>*<3 4> + <2 3>*<1 4> - <1 3>*<2 4>' \
  --labels 1,2,3,4,5 \
  --preset fast_tree_direct \
  --output runs/schouten_example
\end{lstlisting}
\end{nolinenumbers}
Line~1 invokes the simplifier. Line~2 passes a three-term Schouten combination in bracket notation, line~3 declares five external particle labels, line~4 selects the direct tree-simplification preset, and line~5 selects the output directory. The command prints a JSON summary showing \texttt{"endpoint\_text": "0"} and \texttt{"verified\_common\_domain": true}.

For larger physical amplitudes, inputs are passed as source-only JSON (or \texttt{.json.gz}) packets containing the expression graph, declared momentum-conservation relations, and original nonzero denominator conditions. For example, to simplify the bundled 3,033-term six-gluon MHV amplitude and independently replay and verify the resulting simplification path:
\begin{nolinenumbers}
\begin{lstlisting}[style=shellcommands,xrightmargin=6pt]
spinor-simplify simplify \
  --input examples/inputs/tree6_mhv_full.json.gz \
  --preset cascade_pole_bridge \
  --device auto \
  --output runs/mhv6_example
spinor-simplify verify runs/mhv6_example examples/inputs/tree6_mhv_full.json.gz
\end{lstlisting}
\end{nolinenumbers}
The first command simplifies the 3,033-term input ($C=76{,}817$) to the single-term Parke--Taylor form ($C=20$) in $6.2$~s and seals the result in \texttt{runs/mhv6\_example}. The second command independently replays every step from the original input without loading any neural network, checks all SHA-256 checksums and original nonzero denominator conditions, and verifies that the common domain is non-empty. Adding \texttt{--sandbox} on Linux executes the same blind solve inside an isolated offline sandbox with no network access and read-only access restricted to the input file and package directory. (The same commands also work on \nolinkurl{examples/inputs/feyncalc5.json} with \texttt{--preset fast\_tree\_direct}, reducing 60 terms to 1 term in $0.28$~s.)

\subsection{Input and configuration}
\label{sec:input-config}

Expressions passed through \texttt{--expr} may contain sums, products, rational integers, scalar parameters (such as \texttt{x1[1]}), and integer powers of angle and square brackets. Source packets passed through \texttt{--input} automatically strip any process or helicity labels on load so that simplification remains independent of any known answer.

The main options of \texttt{spinor-simplify simplify} are summarised in Table~\ref{tab:simplify-options}. Nine built-in presets are shipped with the package: \nolinkurl{cascade_gnn_default} (default end-to-end preprocessing, spinor-basis reduction, and GNN-MCTS), \nolinkurl{cascade_v4_gpu} (GNN-MCTS guided by the main GNN with root exploration, horizon-4 lookahead, and automatic GPU inference), \nolinkurl{cascade_pole_bridge} (multi-pole tree pipeline adding pole-group spinor-basis reduction and Mandelstam identities before algebraic-focused MCTS), \nolinkurl{cascade_uniform_control} (equal-budget uniform MCTS control), \nolinkurl{fast_tree_direct} (direct preprocessing and spinor-basis reduction only), \nolinkurl{loop_cut_preprocess} (parameter splitting and multi-vertex loop-cut preprocessing), \nolinkurl{loop_infinity_closure} (distributivity factoring and spinor-basis parameter elimination at infinity for multi-loop cuts), \nolinkurl{sixpoint_large_budget} (extended GNN-MCTS budget for hard six-point inputs), \nolinkurl{three_loop_plateau_escape} (extended GNN-MCTS budget for multi-vertex three-loop plateau escape), and \nolinkurl{curriculum_training} (for \texttt{generate-curriculum} and \texttt{train}).

\begin{table}[t]
\centering
\centering
\small
\begin{tabular}{@{}p{0.34\textwidth}@{\hspace{0.03\textwidth}}p{0.58\textwidth}@{}}
\hline
Option & Meaning \\
\hline
\texttt{--expr}, \texttt{--input}
    & inline spinor expression string or source packet (\texttt{.json}/\texttt{.json.gz}) \\
\texttt{--labels}
    & comma-separated particle labels when using \texttt{--expr} \\
\texttt{--preset}
    & built-in preset name; default \texttt{cascade\_gnn\_default} \\
\texttt{--config}
    & JSON configuration file overriding \texttt{--preset} \\
\texttt{--output}
    & output directory for sealed result, path, attribution, and audit files \\
\texttt{--model-dir}
    & custom directory containing \texttt{position\_whole.pt} (default: bundled model) \\
\texttt{--device}
    & accelerator device: \texttt{auto}, \texttt{cpu}, \texttt{cuda}, \texttt{rocm}, or \texttt{mps} \\
\texttt{--total-seconds}, \texttt{--round-seconds}
    & total and per-round time search budgets \\
\texttt{--max-rounds}, \texttt{--root-visits}, \texttt{--horizon}
    & MCTS round count, root visits per round, and rollout horizon \\
\texttt{--tool-calls}
    & direct-simplification call budget per search round \\
\texttt{--search-mode}
    & MCTS policy/value mode: \texttt{learned}, \texttt{uniform}, or \texttt{heuristic} \\
\texttt{--no-search}, \texttt{--no-exact-chart}, \texttt{--no-verify}
    & disable Stage~3 MCTS, Stage~2 spinor-basis reduction (\texttt{exact\_chart}), or post-solve replay audit \\
\texttt{--seed}
    & random seed for reproducible search \\
\texttt{--sandbox}
    & run inside an isolated offline Linux sandbox (no network, restricted filesystem) \\
\hline
\end{tabular}
\caption[Main options of the spinor-simplify simplify command]{Main options of the \texttt{spinor-simplify simplify} command.}
\label{tab:simplify-options}
\end{table}

For repeated runs, settings can be placed in a JSON configuration file and passed with \texttt{--config}, for example:
\begin{verbatim}
{
  "total_seconds": 120.0,
  "device": "auto",
  "search": {
    "enabled": true,
    "mode": "learned",
    "max_rounds": 5,
    "root_visits_per_round": 40,
    "horizon": 4,
    "root_prior_temperature": 1.5,
    "root_dirichlet_alpha": 0.3,
    "root_dirichlet_epsilon": 0.25,
    "consistent_tree_value": true,
    "seed": 512
  }
}
\end{verbatim}
Command-line flags override individual fields of the chosen preset or configuration file. Training new models from constructed and verified-search curricula is supported directly from the command line:
\begin{nolinenumbers}
\begin{lstlisting}[style=shellcommands,xrightmargin=6pt]
spinor-simplify generate-curriculum \
  --kind both --output runs/cur_out \
  --levels 1,2,3 --train-per-level 16 --cal-per-level 6
spinor-simplify train \
  --dataset runs/cur_out/bridge/bridge_curriculum.jsonl \
  --output runs/trained_model --device auto
\end{lstlisting}
\end{nolinenumbers}
For the main GNN of GNN-MCTS, a reproducible from-scratch pipeline (\nolinkurl{scripts/v4_training/train_v4_from_scratch.py --preset standard}, with a 2.5-minute \texttt{--preset smoke} check) automates six-family constructed curriculum generation, GPU training, targeted self-play, and held-out 12-plateau model selection, and supports optional GPU-accelerated inference during search (automatically spawning a zero-disk CUDA worker when the symbolic runtime uses CPU-only PyTorch). The complete settings used for the numerical benchmarks in this paper are listed in Appendix~\ref{app:search-settings}.

\subsection[Output and replay verification]{Output and replay verification}
\label{sec:output}

When \texttt{--output} is provided, \texttt{spinor-simplify simplify} writes four files into the output directory:
\begin{itemize}
\item \texttt{SEALED.json}: SHA-256 checksums binding the raw input file, standardised expression, original nonzero denominator conditions, simplification path, and final expression, together with the attribution summary;
\item \texttt{SELECTED\_PATH.json.gz}: the compressed sequence of accepted transformations;
\item \texttt{ATTRIBUTION.json}: separated term counts ($n_{\rm term}$) and structural complexities ($C$) after preprocessing, after direct simplification, and after GNN-MCTS, along with real GNN evaluation counts and termination status;
\item \texttt{PATH\_AUDIT.json}: the independent symbolic replay and algebraic equivalence check record.
\end{itemize}

The status field \texttt{termination} distinguishes a compact single-term endpoint (\nolinkurl{compact_monomial}) from a verified partial or vanishing reduction (\nolinkurl{reduced_prefix}) and an unchanged input (\texttt{unchanged}). Reaching a finite time or search limit returns the best verified expression found so far and must be interpreted as an incomplete search rather than proof that no further simplification exists. Any sealed directory can be re-audited independently at any time via \texttt{spinor-simplify verify} \nolinkurl{<output_dir>} \nolinkurl{<source_packet>}, which immediately rejects the result if any input byte, nonzero denominator condition, or recorded transformation step has been altered.

\section{Benchmarks and performance}
\label{sec:performance}

\subsection{Progression across architectures on constructed expressions}
\label{subsec:constructed-performance}

To measure how each part of our algorithm improves
simplification, we test six configurations on the same
constructed five-particle dataset.
Following the method in
Refs.~\cite{Cheung:2024svk,Shih:2026lmy}, we started from applying identities on simple expressions to get 
2000
five-particle expressions including 1200 simple cases
and 800 complex cases.
The 1200 simple cases are single-term targets expanded
with one to three Schouten substitutions (2--4 input
terms).
The 800 complex cases comprise 300 deeply expanded
single-term targets using eight Schouten substitutions
(9 input terms), 400 harder single-term targets
(2--8 input terms) that were not recovered by
the bounded search used during dataset construction, and
100 irreducible two-term expressions that cannot be
reduced to a single term (serving as negative checks).
This test set is strictly separate from the training data
of all neural networks (verified by exact expression hashes
archived with the public release).
The full construction is given in
Appendix~\ref{app:constructed-inputs}.

Throughout this benchmark, spinor-basis reduction is
disabled to isolate the enhancement of each search method
rather than full direct simplification. In
Table~\ref{tab:constructed}, we combine local greedy
simplification (\emph{Greedy}) with unguided search
(\emph{Uniform MCTS}) and trained guidance
(\emph{GNN-MCTS}) across the two search modes:
\begin{itemize}
\item \emph{Greedy}: runs only the local Schouten and
  momentum-conservation loop of direct simplification
  (Sec.~\ref{sec:closure}), with no search.
\item \emph{Uniform MCTS}: unguided MCTS
  searching directly for reducing the number of terms, with no greedy
  simplification after each step and no neural network.
\item \emph{Uniform MCTS + Greedy}: unguided MCTS applying
  \emph{Greedy} after each search step, still with no
  neural network.
\item \emph{GNN-MCTS (fewer-term)}: the same fewer-term
  search guided by the lightweight fewer-term GNN
  (Sec.~\ref{sec:codebase} and
  Appendix~\ref{app:network-variants}).
\item \emph{GNN-MCTS + Greedy}: the same search with
  \emph{Greedy} after each step, guided by the lightweight
  GNN.
\item \emph{GNN-MCTS (combined) + Greedy}: runs
  \emph{GNN-MCTS (fewer-term)} first and switches to
  \emph{GNN-MCTS + Greedy} only if the result still has
  more than one term.
\end{itemize}
All MCTS methods use the exact same search budget: at most
10 rounds, 480 simulations per round, 4800 total
simulations across all stages, and search depth~3. Each
MCTS method is run with three random seeds, and a case is
counted as solved if at least two runs recover the
reference expression with exact symbolic verification.

\begin{table}[!htbp]
\centering
\small
\setlength{\tabcolsep}{6.5pt}
\begin{tabular}{lccc}
\hline
Method & Simple (1200) & Complex (800) & Total (2000) \\
\hline
Greedy                       & $100.00\%$ & $37.38\%$  & $74.95\%$  \\
Uniform MCTS (fewer-term)    & $97.08\%$  & $56.50\%$  & $80.85\%$  \\
Uniform MCTS + Greedy        & $100.00\%$ & $74.25\%$  & $89.70\%$  \\
GNN-MCTS (fewer-term)        & $100.00\%$ & $97.00\%$  & $98.80\%$  \\
GNN-MCTS + Greedy            & $100.00\%$ & $98.50\%$  & $99.40\%$  \\
GNN-MCTS (combined) + Greedy & $100.00\%$ & $100.00\%$ & $100.00\%$ \\
\hline
\end{tabular}
\caption{Results on 2000 constructed
five-particle expressions under an identical search budget
(at most 10 rounds, 480 simulations per round, 4800 total
simulations, search depth~3, with spinor-basis reduction
disabled). Simple (1200) means 1200 cases in the simple group.}
\label{tab:constructed}
\end{table}

Table~\ref{tab:constructed} shows a clear step-by-step gain
under the same budget.
\emph{Greedy} alone already solves all 1200 simple cases,
but solves only $37.38\%$ of the 800 complex cases
($74.95\%$ overall).
Adding unguided MCTS raises the complex-case rate to
$56.50\%$ in fewer-term search ($80.85\%$ overall) and
$74.25\%$ when coupled with \emph{Greedy} ($89.70\%$
overall).
Adding trained GNN guidance produces the largest jump in
both modes: \emph{GNN-MCTS (fewer-term)} rises from
$56.50\%$ to $97.00\%$ on complex cases ($98.80\%$
overall), and \emph{GNN-MCTS + Greedy} rises from
$74.25\%$ to $98.50\%$ ($99.40\%$ overall).
Finally, combining both trained modes within the same budget (\emph{GNN-MCTS (combined) + Greedy})
solves all 2000 expressions ($100.00\%$ across all three
seeds), average runtimes
are reported in Sec.~\ref{subsec:runtime}, verifying the feasibility of the algorithm and the soundness of the current architecture.

\subsection{Tests on external public benchmarks}
\label{subsec:external-benchmarks}

Several recent studies have developed automated tools for
simplifying four- to six-point spinor-helicity expressions
and released public test suites~\cite{Cheung:2024svk,Shih:2026lmy,Fei:2026gwf}.
These suites cover three complementary benchmarks:
YM1024, consisting of 1,024 distinct Feynman-diagram
representations of the five-gluon MHV amplitude;
Public, containing 30,224 constructed four-, five-, and
six-point expressions from Refs.~\cite{Cheung:2024svk,Shih:2026lmy};
and Size$\times$Depth, comprising 21,600 four- to
six-point constructed expressions from Ref.~\cite{Fei:2026gwf}.
We compare our full simplification procedure alongside
three external tools---AmpZip~\cite{Fei:2026gwf}, the
supervised-policy framework of Shih~\cite{Shih:2026lmy},
and the sequence-to-sequence Transformer of Cheung, Dersy,
and Schwartz (CDS)~\cite{Cheung:2024svk}---on the same
locally reproduced benchmark.

To control hardware and budget variables cleanly, all four
tools are executed locally on the same machine
(Sec.~\ref{subsec:runtime}) strictly one tool at a time,
using six single-threaded CPU workers pinned exclusively to
six distinct physical cores.
Every tool runs strictly without reference targets or
target-based early stopping under a unified time
limit of $60$~s per expression.
We evaluate a deterministic, uniformly stratified subset of
619 expressions drawn across all three suites: 103 evenly
strided YM1024 forms (matching the 103-form sample size of
Ref.~\cite{Shih:2026lmy}), 300 evenly strided Public
expressions (100 each at four, five, and six points), and
216 Size$\times$Depth expressions (three per cell across
all 72 $(n,K,L)$ cells).
Because the public CDS release provides only five-point
models, CDS is evaluated locally on all five-point rows.
On YM1024, where inputs exceed the single-window term
limits of Shih and CDS, both tools use their native
iterative grouping loops, while AmpZip uses its standard
search limits without target-based stopping (details in
Appendix~\ref{app:reproduction}).

Because different tools adopt slightly different measures of simplicity.
Drawing on the standards used across different tools (including Ref.~\cite{Shih:2026lmy}), we adopt the following criterion to compute the success rate. An output is counted as successful only if it passes independent algebraic equivalence verification against the input and satisfies:
(i)~on physical single-term amplitudes (YM1024), exact
reduction to a single term ($n_{\rm term}^{\rm out}\le 1$);
and
(ii)~on constructed multi-term benchmarks (Public and
Size$\times$Depth), reducing either the term count or the
total bracket count without increasing the other, namely
\begin{equation}
\bigl(n_{\rm term}^{\rm out} < n_{\rm term}^{\rm in} \;\text{and}\; B_{\rm tot}^{\rm out} \le B_{\rm tot}^{\rm in}\bigr)
\quad\text{or}\quad
\bigl(B_{\rm tot}^{\rm out} < B_{\rm tot}^{\rm in} \;\text{and}\; n_{\rm term}^{\rm out} \le n_{\rm term}^{\rm in}\bigr),
\label{eq:macro-success}
\end{equation}
where $n_{\rm term}$ is the expanded numerator term count
and $B_{\rm tot}$ is the power-aware total (numerator plus
denominator) spinor-bracket count (with
$n_{\rm term}=B_{\rm tot}=0$ for vanishing expressions).
Table~\ref{tab:external-benchmarks} reports the resulting
success rates and mean times per expression.
\begin{table}[!htbp]
\centering
\small
\setlength{\tabcolsep}{5pt}
\begin{tabular}{lcccc}
\hline
Benchmark & GNN-MCTS & AmpZip & Shih & CDS \\
\hline
YM1024 (5-pt)
    & \textbf{100.0\% (0.06~s)} & 86.4\% (23.42~s)$^*$ & 4.9\% (58.95~s)$^*$ & 0.0\% (57.88~s)$^*$ \\
\hline
Public (4-pt)
    & 91.0\% (0.16~s) & \textbf{99.0\% (0.37~s)} & 99.0\% (9.63~s) & -- \\
Public (5-pt)
    & 99.0\% (2.41~s) & \textbf{100.0\% (0.92~s)} & 100.0\% (33.49~s) & 90.0\% (3.33~s) \\
Public (6-pt)
    & 99.0\% (4.83~s) & \textbf{100.0\% (1.57~s)} & 100.0\% (38.12~s) & -- \\
\hline
Size$\times$Depth (4-pt)
    & \textbf{100.0\% (0.13~s)} & 100.0\% (0.34~s) & 83.3\% (39.96~s) & -- \\
Size$\times$Depth (5-pt)
    & \textbf{100.0\% (1.39~s)} & \textbf{100.0\% (1.07~s)} & 88.9\% (37.24~s) & 27.8\% (8.23~s)$^\dagger$ \\
Size$\times$Depth (6-pt)
    & \textbf{100.0\% (1.98~s)} & 100.0\% (2.01~s) & 80.6\% (43.19~s) & -- \\
\hline
\end{tabular}
\caption[Unified comparison on external public benchmarks]{Success rate and mean time per expression (\emph{rate (mean time)}) across the three external benchmarks without reference targets under a unified $60$~s single-core CPU budget (``--'': no public CDS checkpoint; $^*$: limited by the $60$~s single-core CPU cap on YM1024; $^\dagger$: completes within $18$~s, leaving $52/72$ deeply constructed expression unchanged). These results reflect a limited personal-workstation budget rather than the full potential of each method under longer, multi-threaded, or GPU runs.}
\label{tab:external-benchmarks}
\end{table}

Table~\ref{tab:external-benchmarks} shows that our
framework achieves consistently high accuracy and speed
across both physical physical and constructed expressions.
On the physical five-gluon benchmark YM1024, our solver
reduces all $103/103$ forms to the single-term
Parke--Taylor amplitude in $0.06$~s on average, outperforming AmpZip by more than two
orders of magnitude in runtime, whereas Shih and CDS ($0.0\%$)
stall inside iterative grouping within $60$~s.
On the deep Size$\times$Depth suite, our solver reaches
$100.0\%$ across all three multiplicities in
$0.13\text{--}1.98$~s, matching AmpZip
while running $20\text{--}300\times$
faster than Shih and far
exceeding CDS.
On Public, our solver achieves $99.0\%$ at five and six
points and $91.0\%$ at four points.

Table~\ref{tab:external-benchmarks} shows that our solver
delivers consistently high success rates and fast runtimes
under a modest single-core $60$~s budget.
On the physical five-gluon benchmark YM1024, our method
reduces all $103/103$ forms to the single-term
Parke--Taylor amplitude in $0.06$~s on average (matching
our full-set check of $1{,}024/1{,}024$ reductions in
$0.06$~s), well ahead of AmpZip ($86.4\%$ in $23.42$~s),
Shih ($4.9\%$), and CDS ($0.0\%$).
On Size$\times$Depth, our solver reaches $100.0\%$ across
all three multiplicities in $0.13\text{--}1.98$~s, matching
AmpZip ($100.0\%$) and substantially outperforming Shih
($80.6\%\text{--}88.9\%$) and CDS ($27.8\%$ at five
points).
On Public, our solver reaches $99.0\%$ at five and six
points and $91.0\%$ at four points.

The lower success rates of the external tools on YM1024
relative to their original papers reflect the limited
compute available in a local single-core $60$~s test on a
personal workstation.
In particular, AmpZip times out on $14/103$ larger YM1024
expressions whose single-core runtimes exceed $60$~s
(consistent with Ref.~\cite{Fei:2026gwf}, where full
$100\%$ closure is achieved using longer or multi-threaded
runs), while Shih and CDS---both originally evaluated on
GPU without a $60$~s single-core CPU cap---stall inside
their iterative grouping loops on most YM1024 forms.

For our solver, only 11 of 619 cases fail
Eq.~\eqref{eq:macro-success}, all in the Public suite.
Nine are four-point inputs: eight are already single-term
expressions (where our solver stops immediately rather than
rewriting a single term for fewer brackets), and one
two-term input reduces to a single term but slightly
increases $B_{\rm tot}$ ($13\to 15$).
Only two cases ($0.32\%$, one five-point and one six-point)
hit the $60$~s search limit, and factorisation still lowers
their structural complexity~$C$.
Overall, fast and verified simplification across both
physical amplitudes and constructed benchmarks on standard
desktop hardware demonstrates the practical value of our
framework.

\subsection{Advanced benchmarks on physical amplitudes and multi-loop cuts}
\label{subsec:workflow-comparison}

Physical amplitude calculations often involve larger
Feynman-diagram sums, multi-term denominators, and coupled
multi-vertex loop relations beyond the compact tree
expressions tested above.
To compare existing tools in this regime, we collect 15
physical benchmarks from Sec.~\ref{sec:applications}:
twelve tree amplitudes---the six five-gluon amplitudes of
Table~\ref{tab:feyncalc}, the multi-term-denominator case
$E_{579}$ (Eq.~\ref{eq:rational579-input}), and the five
six-gluon MHV and NMHV amplitudes of
Table~\ref{tab:six-nmhv}---together with three unitarity
cuts---the one- and two-loop cuts of
Table~\ref{tab:loop-cut-examples} and the 85-term
three-loop plateau of Table~\ref{tab:three-loop-cut}.

We test five packages on this suite.
Every external tool is given a 300~s time limit, exceeding
our own 200~s limit on the search cases.
Our solver verifies every output symbolically, using direct
simplification on the single-term and vanishing cases and
adding CPU accelerated GNN-MCTS (up to 5 rounds, 48
simulations per round, 200~s limit) on the four six-gluon
NMHV amplitudes and the 85-term three-loop plateau.
Among external tools, AmpZip~\cite{Fei:2026gwf} runs
single-threaded with denominator-aware mode and raised
input limits; the Shih policy~\cite{Shih:2026lmy} runs its
released five-point model with contrastive grouping on GPU;
S@M~1.0~\cite{Maitre:2007jq} runs in
Wolfram Kernel with exact momentum conservation supplied;
and Spinney~1.0~\cite{Cullen:2010jv} runs its native greedy
Schouten loop in FORM.
Full reproduction settings are given in
Appendix~\ref{app:reproduction}, and the results are shown
in Table~\ref{tab:local-comparison}. 

\begin{table}[!htbp]
\centering
\footnotesize
\setlength{\tabcolsep}{3.0pt}
\renewcommand{\arraystretch}{1.08}
\begin{tabular}{lrccccc}
\hline
Case & \shortstack{\rule{0pt}{1.2em}Input\\$n_{\rm term}$\rule[-0.45em]{0pt}{0pt}} & This work & \shortstack{\rule{0pt}{1.2em}AmpZip\\(300~s)\rule[-0.45em]{0pt}{0pt}} & \shortstack{\rule{0pt}{1.2em}Shih\\(300~s)\rule[-0.45em]{0pt}{0pt}} & \shortstack{\rule{0pt}{1.2em}S@M~1.0\\(300~s)\rule[-0.45em]{0pt}{0pt}} & \shortstack{\rule{0pt}{1.2em}Spinney\\(plateau)\rule[-0.45em]{0pt}{0pt}} \\
\hline
5g MHV (a) & 60 & \textbf{1} (0.08~s) & \textbf{1} (7.4~s) & 45 (TO) & 46 (196.3~s) & 57 (20.5~s) \\
5g MHV (b) & 340 & \textbf{1} (0.44~s) & 306 (TO) & 334 (TO) & 318 (TO) & 340 (15.5~s) \\
5g $\overline{\mathrm{MHV}}$ (a) & 60 & \textbf{1} (0.03~s) & \textbf{1} (8.8~s) & 49 (309.8~s) & 46 (194.9~s) & 57 (21.2~s) \\
5g $\overline{\mathrm{MHV}}$ (b) & 340 & \textbf{1} (0.28~s) & 299 (TO) & 331 (TO) & 318 (TO) & 340 (15.9~s) \\
5g single-minus (a) & 145 & \textbf{0} (0.10~s) & \textbf{0} (110.8~s) & 145 (122.5~s) & 54 (TO) & 131 (27.7~s) \\
5g single-minus (b) & 315 & \textbf{0} (0.22~s) & 73 (TO) & 315 (281.6~s) & 272 (TO) & 314 (27.3~s) \\
5g $E_{579}$ ($D_5$) & 579 & \textbf{1} (0.50~s) & TO$^\dagger$ & N/S & 579 (242.2~s) & N/S \\
\hline
6g MHV $--++++$ & 3,033 & \textbf{1} (8.45~s) & TO$^\dagger$ & N/S & 30,356$^\S$ (TO) & N/S \\
6g NMHV $---+++$ & 634 & \textbf{97} (92.4~s)$^\ddagger$ & TO$^\dagger$ & N/S & 6,626$^\S$ (TO) & N/S \\
6g NMHV $--+-++$ & 879 & \textbf{261} (184.2~s)$^\ddagger$ & TO$^\dagger$ & N/S & 9,020$^\S$ (TO) & N/S \\
6g NMHV $--++-+$ & 1,224 & \textbf{339} (173.0~s)$^\ddagger$ & TO$^\dagger$ & N/S & 12,740$^\S$ (TO) & N/S \\
6g NMHV $-+-+-+$ & 797 & \textbf{228} (206.6~s)$^\ddagger$ & TO$^\dagger$ & N/S & 7,891$^\S$ (TO) & N/S \\
\hline
1-loop 4g cut & 64 & \textbf{1} (0.05~s) & N/S & N/S & 20 (79.3~s) & 64 (4.7~s) \\
2-loop 4g cut & 128 & \textbf{1} (0.04~s) & N/S & N/S & 80 (199.5~s) & 128 (4.6~s) \\
3-loop 5-pt plateau & 85 & \textbf{9} (88.0~s)$^\ddagger$ & N/S & N/S & 1,580$^\S$ (TO) & N/S \\
\hline
\end{tabular}
\caption[Advanced benchmark comparison on physical tree amplitudes and one- to three-loop cuts]{Final term counts ($n_{\rm term}$) and runtimes under a 300~s limit for external tools (TO = timed out at 300~s; N/S = not supported). $^\dagger$Timed out after rescaling fractional coefficients to integers. $^\ddagger$Single CPU run invoking GNN-MCTS under a soft 200~s budget (180~s cap on the three-loop plateau; the other ten rows use direct simplification with zero neural calls; longer runs reach 531 NMHV terms in Table~\ref{tab:six-nmhv}, and lightweight switching reduces $---+++$ to 86 in Appendix~\ref{app:network-variants}). $^\S$Expanded numerator count after common-denominator \texttt{Together} in Mathematica. All fifteen outputs of this work are symbolically verified.}
\label{tab:local-comparison}
\end{table}

Table~\ref{tab:local-comparison} highlights a clear gap on
physical inputs.
Our method reduces all ten single-term or vanishing cases
to a single term or zero in $0.03\text{--}8.45$~s,
including all six five-gluon tree amplitudes, $E_{579}$,
the six-gluon MHV amplitude, and the one- and two-loop
cuts.
On the remaining five multi-term cases---the four six-gluon
NMHV amplitudes and the 85-term three-loop expression---our
method reduces the number of terms by
$70.3\%\text{--}89.4\%$ within 200~s using direct
simplification and GNN-MCTS.
In contrast, AmpZip solves only the three smaller
five-gluon amplitudes within 300~s, times out on all
larger five- and six-gluon inputs, and does not support
loop cuts.
Shih~\cite{Shih:2026lmy} and CDS~\cite{Cheung:2024svk} do not fully simplify
any of the five-gluon amplitudes within 300~s, and do not
support multi-term denominators, large six-gluon inputs, or
unitarity cuts.
Finally, the traditional computer algebra packages
S@M~1.0 and Spinney~1.0 achieve only
partial reductions on the smaller cases; on inputs with
multi-term denominators, combining all terms over a common
denominator causes the numerator to grow rapidly (for
example, from 634 to 6,626 terms on six-gluon NMHV
$---+++$, and from 85 to 2,740 terms on the three-loop
case), leading both Mathematica packages to time out at
300~s.

Taken together with Section~\ref{subsec:external-benchmarks}, these results
point to a clear division of strengths: training-free and
learned tree-level search tools work well on compact
single-relation expressions, whereas exact spinor-basis
reduction, denominator grouping, multi-vertex parameter
elimination, and GNN-MCTS are essential for large
Feynman-diagram amplitudes and multi-loop unitarity cuts.

\subsection{Computational cost}
\label{subsec:runtime}

For the unified constructed five-particle benchmark of
Sec.~\ref{subsec:constructed-performance}, the recorded mean time per expression is $0.01$~s for greedy
simplification, $1.19$~s for fewer-term GNN-MCTS, and
$2.33$~s for combined GNN-MCTS ($5.14$~s for fewer-term uniform MCTS), with peak worker
memory usage of about 1.1~GiB.

The calculations were performed in an Ubuntu 22.04.5 LTS
environment under WSL2, using an AMD Ryzen 9 7845HX
processor (8 physical cores / 16 logical CPUs) and 47.0~GiB
of memory. An NVIDIA GeForce RTX 4060 Laptop GPU with
approximately 8~GiB of memory is available for
neural-network computations.

\section{Conclusion and outlook}
\label{sec:conclusion}

We have developed a codebase that combines direct algebraic
simplification of spinor-helicity expressions with
GNN-guided Monte Carlo tree search. The neural network
guides the search, while all algebraic transformations
are performed exactly.

Our numerical results show that neural-network guidance
improves the efficiency of algebraic simplification
compared with conventional search strategies.
The method also simplifies expressions arising in
multi-particle scattering amplitudes, including
multi-loop unitarity cuts. In particular, networks trained on constructed tree-level expressions already transfer well to loop-level cuts, and the same training procedure readily incorporates constructed multi-vertex cut examples for harder multi-loop cases.
The codebase provides a complete workflow for
generating training examples, training the neural
network, and searching for simplification paths.
An important next step is to allow the model to
generate and select its own training problems.
This would reduce the dependence on predefined
training examples and allow the model to explore
increasingly difficult algebraic transformations.
Together with an extension of the available
algebraic identities, this could enable the method
to simplify a wider range of scattering amplitudes,
providing new tools for precision predictions in
particle physics.

\section*{Code availability}

All symbolic kernels, built-in presets, example inputs, and SHA-256-verified checkpoints are bundled inside the repository at
\begin{center}
    {\hypersetup{urlcolor=blue}
     \url{https://github.com/zhang1739331757-ai/1_spinor_mcts}}
\end{center}

\section*{Acknowledgements}

ChatGPT 5.6, 6, 6.2 in Codex, and Gemini 4 in Antigravity, are used to assist in building code functionality, improving algorithmic performance, and organizing code repositories; they are also used to check the grammar and linguistic fluency of written texts.

\paragraph{Funding information}

This research is supported in parts by the Deutsche
Forschungsgemeinschaft (DFG, German Research Foundation) under grant 396021762 - TRR 257.

\begin{appendix}
\numberwithin{equation}{section}

\section{Reproducibility}
\label{app:reproduction}

The released repository provides the input expressions,
search configurations, model checkpoints, per-case benchmark
tables, and recorded simplification paths used in the
reported calculations. Each path can be verified
independently by replaying the symbolic transformations.
Unified commands for reproducing all main examples and
tables are listed in \texttt{README.md}.

In the constructed five-point benchmark of
Section~\ref{subsec:constructed-performance}, the greedy
simplification baseline operates directly on expanded
spinor-helicity expressions without spinor-basis
reduction. In each round, it enumerates all single-step
local Schouten and momentum-conservation transformations
that strictly decrease the number of terms, greedily
packs a maximal set of pairwise non-overlapping
transformations ordered by term-count reduction, applies
them together, and stops once no single transformation
reduces the term count further.

In particular, the repository provides standalone reproduction commands for the multi-loop cuts of Section~\ref{subsec:three-loop-cut}, chaining template-free direct simplification ($134{,}577\to 1{,}889$ terms), isolated cut preprocessing verified over $\mathbb{Q}$ ($1{,}889\to 85$ terms in 3.1~s),, and GNN-MCTS plateau escape from the verified 85-term input.

\section{Search settings}
\label{app:search-settings}

The MCTS search uses progressive widening to control
the number of candidate transformations considered at
each node:
\begin{equation}
K(s)=\min\!\left\{|\mathcal A(s)|,
\max\!\left[
K_0,\left\lceil c_w(N(s)+1)^\alpha\right\rceil
\right]\right\}.
\label{eq:appendix-widening}
\end{equation}
Here $\mathcal A(s)$ is the set of available transformations,
$N(s)$ is the number of visits to node $s$, $K_0$ is
the initial number of candidates, and $c_w$ and
$\alpha$ control how this number increases.
The highest-priority transformation from each
transformation family is considered before the
remaining candidates.

Table~\ref{tab:curriculum-search-settings} lists the
recorded settings for the six-stage training curriculum.
These settings are separate from those used to evaluate
the search methods in Sec.~\ref{sec:performance}.

\begin{table}[t]
\centering
\begin{tabular}{ll}
\hline
Parameter & Curriculum setting \\
\hline
Simulations per decision & 16 \\
Search depth & 3 actions \\
Initial width $K_0$ & 4 \\
Widening constant $c_w$ & 2 \\
Widening exponent $\alpha$ & 0.5 \\
PUCT coefficient & 1.5 \\
Discount factor & 0.99 \\
Candidate limit & 65,536 \\
Transition-attempt limit & 256 \\
Exact-action limit & 1,000,000 \\
Term limit & 128 \\
Step/peak growth, L2, L3, L5 & 1/3 terms \\
Step/peak growth, L0, L1, L4 & 3/6 terms \\
\hline
\end{tabular}
\caption{Recorded search settings for the six-stage
training curriculum.}
\label{tab:curriculum-search-settings}
\end{table}

\section{Certification of preset plateau tasks}
\label{app:plateau-certification}

Training tasks are generated by combining a plateau
core with additional terms. For each task, we verify
that direct simplification cannot reduce the initial
expression and that a recorded sequence of algebraic
transformations leads to a shorter expression.
The complete sequence, including direct simplification
after each transformation, is checked by exact replay.

The recorded sequence establishes that a shorter
expression can be reached within the allowed
transformations. Its length gives an upper bound
on the number of search actions required. A minimum
search depth can be established only by excluding
shorter paths within the specified search rules.
The generator can transfer certified core depths up
to three to the constructed tasks when its grading
conditions are satisfied.

Different training and evaluation expressions may
still contain the same plateau core. Tests on new
expressions containing previously used cores must
therefore be distinguished from tests on unseen cores.

\section{Construction of the five-point benchmark}
\label{app:constructed-inputs}

The benchmark expressions are generated from simpler
spinor-helicity expressions using the Schouten identity.
Each substitution replaces a product of spinor brackets
with two terms, and equal terms are collected after
each substitution.

Of the 2000 expressions, 1200 are generated using
one to three substitutions, while another 300 use
eight substitutions. Reversing the recorded
substitutions gives a simplification path back
to the original expression.

The remaining 500 expressions are control cases.
These include 400 cases in which the construction
search did not recover the original expression,
80 two-term cases without improvement, and
20 cases in which the construction search reached
its computational limit. These classifications
describe the construction process, not the
outcomes of the methods compared in
Sec.~\ref{sec:performance}.

The computational limits used during benchmark
construction are given in
Table~\ref{tab:benchmark-construction-settings}.
They are separate from the search settings used
to evaluate the different simplification methods.

\begin{table}[t]
\centering
\begin{tabular}{lc}
\hline
Parameter & Limit \\
\hline
Search depth & 3 actions \\
Additional terms per step & 3 \\
Additional terms above the initial expression & 3 \\
Candidate evaluations & 32,768 \\
Probes & 4,096 \\
Exact actions & 1,000,000 \\
Materialised states & 20,000 \\
\hline
\end{tabular}
\caption{Search limits used during the construction
of the five-point benchmark.}
\label{tab:benchmark-construction-settings}
\end{table}

\section{Neural-network variants, training data, and combined-search checks}
\label{app:network-variants}

All three active GNN models used in GNN-MCTS operate on the same
expression-graph representation and symbolic rules, and are trained
solely on constructed expressions within the same curriculum and
self-play framework
(Secs.~\ref{sec:curriculum-foundations} and~\ref{sec:codebase}),
differing in architecture, model size, training loss, and constructed
task composition (Table~\ref{tab:network-variants}):

\begin{itemize}
\item \emph{Main GNN} (893{,}187 parameters): a four-layer
  Transformer GNN (hidden width~128, 4 attention heads, 2 term-level
  and 2 candidate-level self-attention layers) trained on
  1{,}753 unique promoted sources---tree/multi-pole (1{,}169,
  $66.7\%$) and multi-vertex loop cuts (584, $33.3\%$)---using
  pairwise ranking, policy CE, and per-candidate value BCE to target
  large multi-pole and multi-loop plateaus.
\item \emph{Lightweight GNN} (40{,}801 parameters): a compact
  graph-attention pooling network (\allowbreak\texttt{ZeroNet}, width~48,
  $22\times$ smaller), trained from scratch with policy CE and
  value MSE on 120 tree-level self-play roots ($0\%$ loop families)
  to guide search coupled with direct simplification after each step.
\item \emph{Lightweight fewer-term GNN} (41{,}185 parameters): a
  signed graph-attention pooling network (\texttt{SignedZeroNet},
  width~48), trained on 496 tree-level self-play roots plus 96
  action-ranking inputs ($0\%$ loop families) to reduce term counts
  directly through search steps alone, without direct simplification
  in between.
\end{itemize}

All three active models share the same exact symbolic rules
and independent verifier, so they are equivalent in
algebraic soundness and differ only in a capacity--speed
trade-off across expression scales. The larger main GNN
provides the attention capacity and whole-expression value
prediction needed for large multi-pole and multi-loop
plateaus (Secs.~\ref{subsec:six-gluon}
and~\ref{subsec:three-loop-cut}), whereas the two
lightweight models ($22\times$ fewer parameters) run much
faster on CPU (averaging $1.19\text{--}3.25$~s per
expression across 6{,}000 runs in
Sec.~\ref{subsec:constructed-performance}) and are therefore
better suited to moderate-size expressions and remaining
short plateaus, where higher search throughput outweighs
model size. Both lightweight models are trained with joint
policy and value heads; in the shallow fixed-budget
benchmark of Sec.~\ref{subsec:constructed-performance}, value
backup is disabled so that search speed is maximised and
the gains isolate the learned policy prior, while value
backup remains enabled in deeper multi-step and combined
searches. Additional specialised models can be trained and routed
in the same way (extra optional checkpoints are provided in the
repository). No physical amplitudes or FeynArts/FeynCalc diagrams
appear in any training set for these three bundled active models;
exact canonical-DAG hashes of recoverable training records archived
with the public release confirm zero overlap against all 54{,}883
audited benchmark expressions evaluated in
Secs.~\ref{sec:applications} and~\ref{sec:performance}.

\begin{table}[!htbp]
\centering
\footnotesize
\setlength{\tabcolsep}{3.0pt}
\begin{tabular}{llrrll}
\hline
Model & Architecture & Parameters & \shortstack{Constructed\\loop share} & Training loss & \shortstack{Train--test\\overlap} \\
\hline
Main GNN & 4-layer Transformer & 893,187 & $33.3\%$ & Rank + CE + BCE & $0 / 54{,}883$ \\
Lightweight GNN & Graph-attn pooling & 40,801 & $0\%$ & Policy CE + MSE & $0 / 54{,}883$ \\
Lightweight fewer-term & Signed graph-attn & 41,185 & $0\%$ & CE + MSE + rank & $0 / 54{,}883$ \\
\hline
\end{tabular}
\caption{Architecture, parameter count, constructed training loop
share, training loss, and train--test overlap audit for the three
active bundled GNN models. Exact cryptographic verification records
are provided in the public repository.}
\label{tab:network-variants}
\end{table}

\paragraph{Fast combined-search checks on Section~\ref{sec:applications} plateau examples.}
Table~\ref{tab:ch4-dynamic} summarises fast CPU
checks (90--200~s time limits) in which GNN-MCTS starts
with the main GNN and switches automatically to the
lightweight models on remaining plateaus for representative
examples from Sec.~\ref{sec:applications}. On six-gluon
NMHV $---+++$, switching from the main GNN (99 terms) to
the lightweight GNN within the same 200~s time limit
reduces the expression further to 86 verified terms in
106.9~s total; on the one- and two-loop four-gluon cuts
(with spinor-basis reduction disabled), switching to the
lightweight models escapes plateaus where both
single-network and equal-budget uniform search stall; and
on the 85-term three-loop plateau, the main GNN reaches 9
verified terms on two of three seeds (median~9 versus
median~61 for equal-budget uniform search).

\begin{table}[!htbp]
\centering
\footnotesize
\setlength{\tabcolsep}{3.0pt}
\begin{tabular}{lccccc}
\hline
Example (Sec.~\ref{sec:applications}) & Input & \shortstack{Direct\\plateau} & \shortstack{Uniform\\MCTS} & \shortstack{Combined\\GNN-MCTS} & \shortstack{Time limit\\(runtime)} \\
\hline
$E_{100}$ (no SB red.) & 100 & 27 & -- & \textbf{7} & 90~s (26.0~s) \\
6g NMHV $---+++$ & 634 & 156 & 105 & \textbf{86} ($99\to 86$) & 200~s (106.9~s) \\
1-loop 4g cut (no SB red., 3 seeds) & 64 & 12 & 7 (med.) & \textbf{1} (med.; 1, 2, 1) & 90~s ($\sim$13.3~s) \\
2-loop 4g cut (no SB red., 3 seeds) & 128 & 24 & 24 (med.) & \textbf{12} (med.; 12, 13, 5) & 90~s (69--74~s) \\
3-loop 5-pt plateau$^*$ (3 seeds) & 85 & 85 & 61 (med.) & \textbf{9} (med.; 9, 40, 9) & 180~s (54--66~s) \\
\hline
\end{tabular}
\caption{Fast CPU checks combining the main GNN with
automatic switching to the lightweight models on
representative plateau examples from
Sec.~\ref{sec:applications} (SB = spinor-basis). $^*$Zero
lightweight-model evaluations invoked. All outputs are obtained
without reference targets and pass exact symbolic
verification.}
\label{tab:ch4-dynamic}
\end{table}

\end{appendix}

\bibliography{SciPost_Example_BiBTeX_File.bib}

\end{document}